\documentclass[acmsmall,screen,nonacm]{acmart}

\usepackage{listings}
\usepackage{array} 
\usepackage{tabularx} 
\usepackage{pdftexcmds} 
\usepackage{wrapfig}
\usepackage{needspace}
\usepackage{float}

\newcommand{\NumFrameworks}{9}
\newcommand{\TimeLimitSeconds}{180}
\newcommand{\NumBenchmarks}{48}

\newcommand{\NumDatasets}{7760}
\newcommand{\NumApplicationAreas}{8}
\newcommand{\NumCharacters}{6}
\newcommand{\NumFeatureTags}{12}

\newcommand{\PercentArrayAPIFunctionsUsed}{34}

\newcommand{\NumLargeQueryBenchmarks}{6}

\newcommand{\NumHighDimensionalBenchmarks}{4}
\newcommand{\RunID}{16927942}

\newcommand{\NumScoredBenchmarks}{45}
\newcommand{\MaxSlowdown}{1000}
\newcommand{\MinBenchmarkProblems}{1}
\newcommand{\MaxBenchmarkProblems}{2{,}201}
\newcommand{\FastestPctCupy}{13}

\newcommand{\WithinTenPctGalley}{4}
\newcommand{\PenalizedSpeedGalley}{193}

\newcommand{\PenalizedSpeedGraphblas}{102}
\newcommand{\FastestPctNumpy}{20}
\newcommand{\CompletionPctNumpy}{54}

\newcommand{\PenalizedSpeedNumpy}{17}

\newcommand{\CompletionPctPytorch}{45}

\newcommand{\PenalizedSpeedPytorch}{45}
\newcommand{\FastestPctPytorchGpu}{12}
\newcommand{\CompletionPctPytorchGpu}{47}

\newcommand{\PenalizedSpeedPytorchGpu}{22}
\newcommand{\FastestPctScipy}{13}

\newcommand{\PenalizedSpeedScorch}{41}
\newcommand{\FastestPctSparse}{9}
\newcommand{\CompletionPctSparse}{59}

\newcommand{\PenalizedSpeedSparse}{17}
\newcommand{\CompletionOthersLow}{20}
\newcommand{\CompletionOthersHigh}{47}
\newcommand{\CrossoverRatio}{10}
\newcommand{\ErrorFailurePct}{58}

\newcommand{\TopWinGalley}{4-Clique Counting}
\newcommand{\TopWinMarginGalley}{14}

\newcommand{\TopWinGraphblas}{MS-BFS}
\newcommand{\TopWinMarginGraphblas}{42}

\newcommand{\WinsCountScipy}{12}
\newcommand{\WinMarginScipy}{2.5}

\AtBeginDocument{%
  }

\definecolor{codegreen}{rgb}{0,0.6,0}
\definecolor{codegray}{rgb}{0.5,0.5,0.5}
\definecolor{codepurple}{rgb}{0.58,0,0.82}
\definecolor{backcolour}{rgb}{0.97,0.97,0.97}

\lstdefinestyle{pythonstyle}{
    backgroundcolor=\color{backcolour},
    commentstyle=\color{codegreen}\itshape,
    keywordstyle=\color{blue}\bfseries,
    numberstyle=\tiny\color{codegray},
    stringstyle=\color{codepurple},
    basicstyle=\ttfamily\footnotesize,
    breakatwhitespace=false,
    breaklines=true,
    captionpos=b,
    keepspaces=true,
    numbers=left,
    numbersep=5pt,
    showspaces=false,
    showstringspaces=false,
    showtabs=false,
    tabsize=4,
    frame=single,
    rulecolor=\color{codegray!40},
    xleftmargin=1.5em,
    framexleftmargin=1.5em
}

\lstdefinestyle{wrapstyle}{
    style=pythonstyle,
    basicstyle=\ttfamily\scriptsize,
    basewidth=0.52em,
    numbers=none,
    xleftmargin=0pt,
    framexleftmargin=0pt,
    aboveskip=0pt,
    belowskip=0pt
}

\setcopyright{none}
\acmJournal{PACMPL}
\acmVolume{1}
\acmNumber{PLDI}
\acmArticle{1}
\acmYear{2027}
\acmMonth{6}
\acmDOI{XXXXXXX.XXXXXXX}

\begin{document}

\title{SAPS: The Sparse Array Programming Suite}

\author{Benjamin D. Berol}
\affiliation{%
  \institution{Georgia Institute of Technology}
  \city{Atlanta}
  \country{USA}}
\email{bberol3@gatech.edu}

\author{Taishan Chen}
\affiliation{%
  \institution{Boston University}
  \city{Boston}
  \country{USA}}
\email{utallow@bu.edu}

\author{Joel Mathew Cherian}
\affiliation{%
  \institution{Georgia Institute of Technology}
  \city{Atlanta}
  \country{USA}}
\email{jcherian32@gatech.edu}

\author{Tarun R. Devi}
\affiliation{%
  \institution{Georgia Institute of Technology}
  \city{Atlanta}
  \country{USA}}
\email{tdevi3@gatech.edu}

\author{Aadharsh Rajkumar}
\affiliation{%
  \institution{Georgia Institute of Technology}
  \city{Atlanta}
  \country{USA}}
\email{arajkumar34@gatech.edu}

\author{Aarav M. Joglekar}
\affiliation{%
  \institution{Georgia Institute of Technology}
  \city{Atlanta}
  \country{USA}}
\email{ajoglekar32@gatech.edu}

\author{Kabir Sahni}
\affiliation{%
  \institution{Georgia Institute of Technology}
  \city{Atlanta}
  \country{USA}}
\email{ksahni30@gatech.edu}

\author{Kyle Deeds}
\affiliation{%
  \institution{Boston University}
  \city{Boston}
  \country{USA}}
\email{kdeeds@bu.edu}

\author{Willow Ahrens}
\affiliation{%
  \institution{Georgia Institute of Technology}
  \city{Atlanta}
  \country{USA}}
\email{ahrens@gatech.edu}

\renewcommand{\shortauthors}{Berol et al.}

\begin{abstract}
Benchmarking sparse frameworks presents a unique challenge.
Sparse applications are highly diverse, from graph algorithms to scientific simulations, making it difficult to identify realistic inputs and bottleneck operations.
The performance of sparse code depends heavily on the interaction of sparsity patterns that are only observed
at runtime, leading to a trade-off between optimization, compilation, and execution.
Finally, sparse compilers have recently advanced to be able to optimize full programs, not just single array operations.
Existing benchmarks fall short of meeting these challenges. They are 1) limited to matrix operations, 2) dataset-only releases with no accompanying programs, 3) restricted to one sparse argument, or 4) focused on single operations in isolation. This has led the community to benchmark their approaches on different hand-picked datasets, with different input languages and different splits between compilation and execution time.

We propose a new benchmark, the Sparse Array Programming Suite (SAPS), to evaluate the performance and productivity of sparse array frameworks and foster fair competition among them.
Like database benchmarks such as JOB or TPC-H, SAPS consists of full applications \textit{and} realistic inputs.
The programs are written in Python using only collective, NumPy-style operations (such as +, *, sum, or reduce) over sparse arrays, with minimal looping and control flow. The operators conform to the widely adopted Python Array API standard, so SAPS runs on any framework that implements it.

While SAPS is an ongoing effort, it already includes \NumBenchmarks{} separate benchmarks. They span a wide variety of domains from tensor factorization algorithms like CANDECOMP/PARAFAC and Higher-Order SVD, to iterative solvers like Conjugate Gradient and GMRES, to machine learning applications like graph neural networks and pruned neural networks.
\end{abstract}



\maketitle

\section{Introduction}
Over the past few decades, sparse computing has grown in interest and investment. CS researchers have made breakthroughs in sparse computational techniques, and users have discovered an ever-widening set of applications for them. Sparse formats efficiently represent arrays that are mostly zero, which naturally occur in real-world datasets.  Initially, sparse computing focused on scientific applications such as finite element methods, multinodal analysis, or the evolution of chemical systems. However, over the years, it has grown to include linear solvers, quantum chemistry, machine learning, graph algorithms, tensor decompositions, and beyond. The evolution in methods used to process sparse arrays has followed the explosion in applications. In the 70s and 80s, experimentation with the storage of sparse matrices led to today's standard formats, e.g., CSR, and iterative solvers that capitalize on them. In the 90s and 00s, sparse formats began to specialize to increasingly complex architectures through blocking, tiling, reordering, and partitioning strategies.

Along the way, several sparse benchmarks have been proposed to measure progress and to help users choose hardware and algorithms. Each benchmark was designed to compare different optimization choices, and holds other aspects of the benchmark fixed. The Spark~\cite{saad_benchmark_1988, saad_spark_1990}, SparseBench~\cite{dongarra_iterative_2001}, D-SAB~\cite{stathis_d-sab_2003}, and Graph500~\cite{sandia_graph500_2017} benchmarks specify almost all aspects of execution, including the workload, inputs, code, and compiler, allowing fair comparison of hardware choices. To aid algorithm development, practitioners began collecting realistic sparse matrices and tensors, including the Harwell-Boeing~\cite{duff_sparse_1982}, MatrixMarket~\cite{boisvert_matrix_1997}, SuiteSparse~\cite{davis_university_2011}, SNAP~\cite{leskovec2016snap}, and FROSTT~\cite{smith_frostt_2017} collections. These efforts were enormously successful in pushing the community to benchmark on real-world data, but they did not specify which problems the data was suitable for. This shortcoming was addressed in several domain-specific benchmarks which emerged to encourage algorithm development, keeping workloads, inputs, and hardware fixed but allowing different implementations. The GAP benchmark specified graph algorithms~\cite{beamer_gap_2017}, Langr et al. specified sparse matrix microkernels such as format conversion or multiplication~\cite{langr_evaluation_2016}, and PASTA specified tensor data processing microkernels~\cite{li_pasta_2019}. While the Einsum Benchmark targeted dense tensors, it demonstrated the challenges of high-dimensional problems and included several sparse workloads~\cite{blacher_einsum_2024}.

While prior benchmark suites were sufficient to test the sparse algorithms of their time, modern sparse frameworks have become categorically more complex and powerful. Sparse tensor compilers have become competitive with handwritten approaches, and can generate sparse code automatically, enabling a massive design space of sparse formats and algorithms~\cite{kjolstad_taco_2017, bik_compilation_1993, bik_compiler_2022, vasilache_composable_nodate, ahrens2025finch, ghorbani_compiling_2023, schleich_optimizing_2023}. To address the increasing complexity in implementations, inspector-executor~\cite{strout_sparse_2018, vuduc_oski:_2005, qu_autosparse_2024} approaches can now optimize sparse matrices at runtime based on observed patterns, specializing formats to data and partitioning data to the processor hierarchy. Moving beyond autotuning, autoschedulers have been developed to automatically generate suitable sparse programs, making fusion, loop ordering, and format selection decisions~\cite{won_waco_2023, ahrens_autoscheduling_2022, deeds_galley_2025, yan2024scorch, dias_sparseauto_2024}. This means that users no longer need to carefully choose between semantically equivalent library calls or hand-select compiler approaches. Due to the ambition of these optimizers, it is even more important to evaluate them and establish their robustness across a wide range of problems and datasets.

This new context highlights some limitations of prior benchmarks that were not previously apparent. Prior benchmarks rarely considered operations involving more than one sparse operand. This precludes testing an optimizer's capacity for sparsity estimation. Similarly, developers might mistakenly use benchmark tensors in unrealistic ways. For example, in the case of sparse-matrix sparse-matrix multiply, implementers may square finite-element matrices~\cite{zhang_gamma_2021, ahrens2025finch}, multiply different randomly constructed finite element matrices \cite{buluc_representation_2008}, or multiply finite element matrices with Erd\H{o}s--R\'enyi graphs \cite{kjolstad_tensor_2019}, all of which are unrealistic use cases. A realistic application such as algebraic multigrid would multiply the matrix on the left and the right by short and narrow matrices constructed by a coarsening algorithm  \cite{buluc_ubiquitous_2025}. Prior benchmarks also fail to capture the trade-offs between optimization and execution time, how such distinctions should be handled, and how inputs to the optimizer should be specified. This leads researchers to report results with different budgets for optimization, reformatting, and transposition. Prior benchmarks do not give an incentive to optimize the experience of end users, or information on how much optimization budget is realistic. Finally, prior benchmarks are not written with compilers in mind. Reference implementations are often written in low-level imperative languages like C or Fortran, after all of the choices regarding formats, loop ordering, and fusion have already been made. Input programs to modern array frameworks like PyTorch and JAX must be written entirely using collective array operations, with minimal control flow or language features. To test their capabilities, benchmarks must be written in a high-level array programming style.

To address these gaps in the benchmark literature, we introduce SAPS, the Sparse Array Programming Suite. The goal of SAPS is to evaluate the performance and productivity of sparse array compiler frameworks and foster fair competition among them.  We make the following contributions:
\begin{enumerate}
\item SAPS provides \NumBenchmarks{} separate benchmarks classified into \NumApplicationAreas{} application areas: Graph Algorithms, Counting and Search, Solvers, Timestepping, Data Analytics, Image Processing, Machine Learning, and Quantum, covering a wide range of use cases for sparse arrays. Our benchmarks are complex, so we also classify their behavior into \NumCharacters{} separate characters: Iterative Fixed Sparsity, Iterative Dynamic Sparsity, Semiring Fixpoints, Boolean Tensor Networks, Numeric Tensor Networks, and Feed-Forward Pipelines. Each benchmark specifies \textit{both} a program and its inputs. SAPS is the first sparse benchmark to include a wide variety of explicit sparse-sparse operations with realistic inputs.
\item SAPS is indexed and archived according to FAIR principles~\cite{wilkinson_fair_2016}. We aim to satisfy the ACM SIGSOFT Empirical Standards for software engineering research \cite{ralph_acm_2021}. Each benchmark is tagged with ACM Computing Concepts identifying areas of application. All input datasets are specified using Binsparse \cite{brock_binsparse_2025}, a standard sparse array format language, and data generators are included. Generator outputs are cached to AWS and mirrored to Zenodo~\cite{saps_zenodo_2026}. SAPS is open source on GitHub~\cite{saps_github_2026}, and each release is archived on Zenodo~\cite{ahrens_sparsearrayprogrammingsuitesparsearrayprogrammingsuite_2026}.
\item SAPS is the first benchmark written intentionally for sparse array program optimizers, such as Scorch or Galley, with easy-to-parse program descriptions. Applications are written by humans using a single block of Python code with standard Array API \cite{reines_arrayapi_2024} collectives and minimal loops, and compilers are given access to the source code during a dedicated compilation phase. The sparse applications are complex, calling \PercentArrayAPIFunctionsUsed\% of the functions in the Array API standard, with operations on five or more simultaneous operands in \NumLargeQueryBenchmarks{} benchmarks and tensors of five or more dimensions in \NumHighDimensionalBenchmarks{}. SAPS is the first sparse benchmark to focus on the trade-off between optimization and execution time, measuring realistic optimization efficacy. Each benchmark includes correctness checks that constrain acceptable optimizations, accounting for floating-point error.
\item We evaluate SAPS on \NumFrameworks{} frameworks: NumPy~\cite{harris_array_2020}, SciPy~\cite{virtanen_scipy_2020}, PyData/Sparse~\cite{abbasi_sparse_2018}, PyTorch (CPU and GPU)~\cite{ansel_pytorch_2024}, CuPy~\cite{okuta_cupy_nodate}, python-graphblas~\cite{welch_python-graphblaspython-graphblas_2024}, Scorch~\cite{yan_fast_2026}, and Galley~\cite{deeds_galley_2025}.
\end{enumerate}

In designing the benchmark, we focus on three research questions:
\begin{enumerate}
  \renewcommand{\theenumi}{RQ\arabic{enumi}}
  \renewcommand{\labelenumi}{\textbf{\theenumi:}}
  \item\label{rq:optimization} How effective are optimizing compilers for optimizing real-world sparse code?
  \item\label{rq:completeness} How complete is the support for sparsity across the sparse ecosystem?
  \item\label{rq:characteristics} How do computational characteristics of sparse programs vary across applications?
\end{enumerate}


\section{Benchmarks}
In our suite, we organize each benchmark into three components. The
\textbf{benchmark} is the program to be run, corresponding to a particular
method or algorithm. Each benchmark is associated with one or more
\textbf{generators}. A generator is a function that produces inputs and
reference outputs for the benchmark. In some applications like graph queries,
the generator may also produce code that the benchmark should run, such as an
einsum specifying the problem. Finally, each input-output pair generated by the
generator is associated with a named \textbf{dataset}. Datasets represent the
atomic unit of execution for the benchmark, and are typically sourced from one
or more pieces of a public dataset collection. Our benchmark includes datasets
spanning the Stanford Large Network Dataset (SNAP) \cite{leskovec_snap_2014},
SuiteSparse Matrix Collection \cite{davis_university_2011}, FROSTT
\cite{smith_frostt_2017}, Open Graph Benchmark~\cite{hu2020open}, and
OpenML~\cite{van_rijn_openml_2013}. Each object (benchmark, generator, or
dataset) is tagged with metadata, including sub-suites, tracing tags, relevant
scholarly references, and ACM Computing Concepts to identify application areas
of the benchmark. Generators inherit the tags of their parent benchmark, and
datasets inherit the tags of their generators. Sections \ref{sec:methodology} and \ref{sec:benchmarks} describe our benchmarks and the process for their selection and implementation.

Each benchmark is written to be agnostic to any particular framework, which is no small feat given the large variation in interface design for sparse frameworks. To achieve this interoperability, we specified benchmarks using standard Array API operators, with a few sparsity-specific extensions such as Binsparse \cite{reines_arrayapi_2024, brock_binsparse_2025}. We provide a standard interface for sparse frameworks to implement, and focused on adding wrappers for major Python frameworks that claim sparse support in published work. Our frameworks allow us to compare many levels of sparse array support and distinct execution strategies, from NumPy, which acts as a dense array framework baseline, to PyData/Sparse, which supports most of the API on multidimensional sparse arrays. 

\makeatletter
\ifnum\pdf@shellescape=1
  \@for\saps@f:=saps_table.py,saps_refs.py,benchmark_summaries.py,metadata.json,references.bib\do{\IfFileExists{\saps@f}{}{}}
  \immediate\write18{rm -f saps_table.failed; python3 saps_table.py > saps_table.log 2>&1 || touch saps_table.failed}
  \IfFileExists{saps_table.failed}{\PackageWarningNoLine{saps}{saps_table.py failed, so benchmark_groups.tex is stale. See saps_table.log}}{}
\else
  \PackageWarningNoLine{saps}{Shell escape is off, so saps_table.py didn't run and benchmark_groups.tex may be stale}
\fi
\makeatother

\begin{table}[tbp]
\footnotesize
\setlength{\tabcolsep}{4pt}
\caption{The SAPS benchmark groups, with their benchmarks, standard datasets, and ACM CCS concepts.}
\label{tab:suites}
\begin{tabular}{@{}>{\raggedright\arraybackslash}p{0.22\linewidth}>{\raggedright\arraybackslash}p{0.75\linewidth}@{}}
\toprule
\textbf{Group} & \textbf{Benchmarks and CCS concepts} \\
\midrule
\textbf{Iterative Graph Algorithms} \newline \texttt{suite-{}\allowbreak{}graphs} \newline 12 benchmarks, 3042 datasets
  & Bellman-Ford, Betweenness Centrality, Breadth-First Search (BFS), Connected Components, FastSV, Floyd-Warshall, Markov Clustering (MCL), Multi-Source Breadth-First Search (MS-BFS), Multi-Source Shortest Paths (MSSP), PageRank, Transitive Closure, Transitive Reduction.
    \newline \textbullet\ \textbf{Mathematics of computing} \textrightarrow\ \textbf{Mathematical software}; \textbf{Mathematical software performance}; \textbf{Graph algorithms}; \textbf{Paths and connectivity problems}. \\
\addlinespace
\textbf{Counting and Search} \newline \texttt{suite-{}\allowbreak{}counting} \newline 6 benchmarks, 3710 datasets
  & 4-Clique Counting, Model Counting, Subgraph Matching, Tic-Tac-Toe Minimax, Triangle Counting, Weighted Model Counting.
    \newline \textbullet\ \textbf{Mathematics of computing} \textrightarrow\ \textbf{Mathematical software}; \textbf{Mathematical software performance}; \textbf{Graph algorithms}; \textbf{Paths and connectivity problems}; \textbf{Probabilistic inference problems}; \textbullet\ \textbf{Hardware} \textrightarrow\ \textbf{Theorem proving and SAT solving}; \textbf{Model checking}; \textbullet\ \textbf{Computing methodologies} \textrightarrow\ \textbf{Game tree search}. \\
\addlinespace
\textbf{Solvers} \newline \texttt{suite-{}\allowbreak{}solvers} \newline 8 benchmarks, 838 datasets
  & AMG-Preconditioned Conjugate Gradients, Block Jacobi-Preconditioned Conjugate Gradients, Conjugate Gradient (CG), Generalized Minimal Residual (GMRES), Jacobi, Jacobi-Preconditioned Conjugate Gradients, Least Squares (LSQR), Linear Programming (LP) Simplex.
    \newline \textbullet\ \textbf{Mathematics of computing} \textrightarrow\ \textbf{Solvers}; \textbf{Mathematical software performance}; \textbf{Numerical analysis}; \textbf{Linear programming}. \\
\addlinespace
\textbf{Timestepping} \newline \texttt{suite-{}\allowbreak{}timestepping} \newline 7 benchmarks, 115 datasets
  & Differential-Algebraic Equation (DAE) Backward Differentiation Formula (BDF), Finite Difference 1D/2D, ODE Integrators: Forward Euler, Backward Euler, Fourth-Order Runge-Kutta (RK4), Particle Simulation.
    \newline \textbullet\ \textbf{Mathematics of computing} \textrightarrow\ \textbf{Solvers}; \textbf{Numerical analysis}; \textit{Differential equations}; \textbf{Mathematical software performance}; \textbf{Discretization}; \textbullet\ \textbf{Computing methodologies} \textrightarrow\ \textbf{Continuous simulation}; \textbf{Simulation types and techniques}; \textbf{Agent / discrete models}. \\
\addlinespace
\textbf{Data Analytics} \newline \texttt{suite-{}\allowbreak{}data-{}\allowbreak{}analytics} \newline 6 benchmarks, 24 datasets
  & Canonical Polyadic Alternating Least Squares (CP-ALS) 3D/4D/5D, Higher-Order Singular Value Decomposition (HOSVD) 3D/4D/5D.
    \newline \textbullet\ \textbf{Mathematics of computing} \textrightarrow\ \textbf{Mathematical software performance}; \textbf{Numerical analysis}; \textbullet\ \textbf{Computing methodologies} \textrightarrow\ \textbf{Factorization methods}. \\
\addlinespace
\textbf{Image Processing} \newline \texttt{suite-{}\allowbreak{}image-{}\allowbreak{}processing} \newline 2 benchmarks, 8 datasets
  & Magnetic Resonance Imaging (MRI) Masked Edge Detection, Magnetic Resonance Imaging (MRI) Sobel Edge Detection.
    \newline \textbullet\ \textbf{Computing methodologies} \textrightarrow\ \textbf{Image processing}; \textbf{Computational photography}; \textbullet\ \textbf{Applied computing} \textrightarrow\ \textbf{Imaging}. \\
\addlinespace
\textbf{Machine Learning} \newline \texttt{suite-{}\allowbreak{}machine-{}\allowbreak{}learning} \newline 5 benchmarks, 14 datasets
  & Graph Convolutional Network (GCN), Graph Convolutional Network (GCN) Backward, Johnson-Lindenstrauss (JL) k-Means, Lottery Ticket Hypothesis (LTH) Conv-2, SimHash Approximate Nearest Neighbor (ANN).
    \newline \textbullet\ \textbf{Computing methodologies} \textrightarrow\ \textbf{Neural networks}; Machine learning algorithms; \textbf{Cluster analysis}; \textbf{Dimensionality reduction and manifold learning}; \textbullet\ \textbf{Mathematics of computing} \textrightarrow\ \textbf{Graph algorithms}; Dimensionality reduction; \textbullet\ \textbf{Information systems} \textrightarrow\ \textbf{Clustering and classification}; \textit{Recommender systems}; \textbf{Information retrieval}; \textbullet\ \textbf{Theory of computation} \textrightarrow\ Nearest neighbor algorithms. \\
\addlinespace
\textbf{Quantum} \newline \texttt{suite-{}\allowbreak{}quantum} \newline 2 benchmarks, 9 datasets
  & Coupled Cluster Singles and Doubles (CCSD), Random Quantum Circuit (RQC) Statevector.
    \newline \textbullet\ \textbf{Computing methodologies} \textrightarrow\ \textbf{Quantum mechanic simulation}; \textbullet\ \textbf{Applied computing} \textrightarrow\ \textbf{Physics}; \textbf{Chemistry}; \textbullet\ \textbf{Hardware} \textrightarrow\ \textbf{Quantum computation}; \textbullet\ \textbf{Computer systems organization} \textrightarrow\ \textbf{Quantum computing}. \\
\bottomrule
\end{tabular}
\end{table}

\subsection{Methodology}\label{sec:methodology}

Our research questions identify \textit{real-world} code as an explicit goal for
the benchmark suite. Ideally, we would have been able to use a rigorous approach such as repository mining \cite{dabic_sampling_2021} to find
applications without any selection bias. However, there are several obstacles
to this approach. First, existing interfaces for sparse array programming are
numerous and vary dramatically. Between SuiteSparse
\cite{suitesparse_graphblas}, cuSPARSE \cite{okuta_cupy_nodate}, MKL Sparse
\cite{intel_mkl_2024}, and the myriad of sparse research projects published over
several years, we must face the fact that there is no standard interface for sparse array programming. Second, users typically do not write sparse applications in an array programming style because optimizers are not currently powerful enough to optimize such applications into efficient implementations. Oftentimes, users invoke existing libraries in specific ways to get the desired performance, or side-step libraries for hand-written kernels. For example, though several graph algorithms can be written in linear algebraic terms \cite{graph_algos_in_la}, linear algebraic interfaces still make up a minority of graph interfaces, with most implementers preferring the more explicit vertex-centric approach \cite{brahmakshatriya_taming_2021, shun_ligra_2013, pandey_terrace_2021}. Third, repository mining often cannot easily recover the datasets and typical problem inputs for common problems. Sparse performance is highly data-dependent, so the exact real-world inputs to sparse code must be recorded. For these reasons, we instead chose to select and implement array-programming benchmarks by hand.

\paragraph{Selection Criteria}
To reduce selection bias, we developed criteria for including a benchmark:
\begin{enumerate}
  \item The application must be cited as an application of sparse computing. While several potential applications can theoretically be implemented with sparse approaches, we are specifically interested in real-world applications. 
  \item The application must be well-established, at least 10 years old. For example, new sparse machine learning approaches are proposed every month (almost all of the 79 references in a recent sparse attention survey are under 5 years old \cite{sun_efficient_2026}). We choose to focus on applications where the motivation for the use of sparsity has been well-established.
  \item The application must have an array-programming style implementation. Certain applications, such as sparse direct solvers \cite{li_overview_2005}, are difficult to specify with existing array programming interfaces. In particular, applications which require several recursive calls or sequential dependencies may not be easily expressed in current array programming styles. While there is promising recent work in expanding tensor compilers to new domains \cite{sundram_compiling_2024, shaikhha_optimizing_2024}, we focus on map-reduce styles of array programming already well-standardized in several forms of compilers and libraries \cite{henry_compilation_2021,deeds_galley_2025,harris_array_2020,davis_algorithm_2019}.
  \item When deciding whether a cluster of related methods should be separate
  benchmarks (for example, different fluxes and different timestepping schemes
  in finite differences), we defer to how such methods are typically discussed
  in the literature. For example, tensor dimensions get separate benchmarks if reference implementations are typically dimension-specific.
\end{enumerate}
In our dataset selection, we focused on finding representative, publicly available datasets that could be justified for each particular application. For example, several sparse numerical linear algebra problems relied on the SuiteSparse Matrix Collection \cite{davis_university_2011}.
Whenever possible, we relied on pre-established datasets for that domain. For example, graph convolutional networks used data from the Open Graph Benchmark.
When established datasets were unavailable for a given problem, we generated representative data deterministically using reference implementations to best simulate actual data. For instance, CCSD relies on the same deterministic pseudorandom fill as the C++ CTF reference. For both synthetic and real datasets, we prioritized variation in sparsity, scale, and structure to accurately assess these frameworks across a variety of applications.


\paragraph{Authoring Guidelines}
Our goal in providing this benchmark is to incentivize the sparse array programming community to make robust frameworks that empower humans to write code more productively. Therefore, our benchmarks are authored by humans and reflect real-world usage patterns and challenges. As benchmark authors, we gave ourselves the freedom to write applications in the styles and idioms that are most natural to us, rather than strictly adhering to a single programming paradigm. We do, however, subject ourselves to several programming guidelines to ensure that the benchmarks are easy for decorators to parse and to expose a sufficient surface area for array frameworks to automatically manage sparsity.
\begin{enumerate}
  \item We only allow ourselves to use Array API functions, such as \texttt{permute\_dims}, \texttt{sum}, \texttt{dot}, or indexing. Because array mutation is not standardized in the Array API, we rely on functional updates and immutable array operations, specified in the Array API ``extras'' category.
  \item All arrays are passed in as explicit arguments, specified using the Binsparse standard for array formats \cite{brock_binsparse_2025}, which allows the hierarchical array formats of TACO \cite{kjolstad_taco_2017}.
  \item Within the benchmark, no function calls are allowed: each benchmark is fully inlined Python code. For-loops and other control flow are kept to a minimum, with exceptions for sequential dependencies between collective updates.
\end{enumerate}

We believe that these guidelines help ensure that the benchmarks are both representative of real-world usage and reduce the overhead of framework-specific adaptations and Python-specific parsing quirks or semantics. Every framework runs the exact same function, meaning every framework fairly compares across a universal implementation instead of a hand-optimized rewrite. We hope to reduce the implementation overhead for researchers implementing tracing or static just-in-time compilers (such as PyTorch's \texttt{torch.compile(func)}) for sparse code, and explicitly design an \texttt{@jit}-friendly benchmarking environment. 

\paragraph{Generative AI Use}
All benchmarks were written by hand. Every benchmark is annotated with a generative AI statement describing how AI might otherwise have been used. AI was used as a coding assistant to help build the harness infrastructure, and to debug and refactor the suite as it grew. All text meant to be read by humans was written by hand.


\subsection{Domains}
To help ensure that our benchmarks are representative of the diverse range of sparse applications, we intentionally stratified our benchmarks across different domains. Because sparse performance depends on both application structure and sparsity pattern, proper domain diversity is required to give a representative view of the efficacy of each framework and have a valid comparison. We chose benchmarks across the \NumApplicationAreas{} domains listed in Table~\ref{tab:suites}.

\subsubsection{Benchmark Structure and FAIR Principles \cite{wilkinson_fair_2016}}

\begin{table}[h]
    \footnotesize
    \setlength{\tabcolsep}{3pt}
    \newcommand{\f}[1]{\textbf{\texttt{#1}}}
    \begin{minipage}[t]{0.37\linewidth}
    \caption{SAPS metadata.}
    \label{tab:structure}
    \begin{tabularx}{\linewidth}{@{}>{\raggedright\arraybackslash}X@{}}
        \toprule
        \f{Key}: \textbf{Description} \\
        \midrule
        \emph{Benchmarks, generators, and datasets} \\
        \f{name}: Unique identifier \\
        \f{pretty\_name}: Display name \\
        \f{description}: A description of the algorithm \\
        \f{suites}: Suites it belongs to (\texttt{test}, \texttt{standard}, \texttt{standard-long}, \texttt{trace}, ...) \\
        \f{concepts}: ACM CCS 2012 XML \cite{coulter_acms_1997} classifying the problem domain \\
        \f{tags}: Suite, concept, and tracing-derived tags (e.g., \texttt{concept-mathematical-software, feature-hypersparse}) \\
        \f{file}: Source file that defines it \\
        \f{freshness}: Hash of its source file, the local files it imports, and the names and versions of its external dependencies \\
        \midrule
        \emph{Benchmarks and generators} \\
        \f{authors}: Contributors \\
        \f{references}: Citations for the source application, algorithm, or data sources \\
        \f{notes}: Implementation notes, describing code and data sources, etc. \\
        \f{ai\_disclosure}: Whether and how generative AI was used \\
        \midrule
        \emph{Benchmarks} \\
        \f{generators}: Its generators \\
        \f{source}: Its source code \\
        \f{correctness}: A description of how the correctness of the benchmark is verified, and which optimizations it allows \\
        \midrule
        \emph{Generators} \\
        \f{datasets}: Its datasets \\
        \f{cacheable}: Whether its generated inputs are cached to AWS and Zenodo \\
        \f{license}: Its open-source license \\
        \midrule
        \emph{Datasets} \\
        \textbf{Source and parameters}: Generator-specific fields, e.g., \texttt{seed}, \texttt{trial} \\
        \bottomrule
    \end{tabularx}
    \end{minipage}\hfill
    \begin{minipage}[t]{0.62\linewidth}
    \caption{FAIR criteria~\cite{wilkinson_fair_2016}.}
    \label{tab:fair}
    \begin{tabularx}{\linewidth}{@{}>{\hsize=1.1\hsize\raggedright\arraybackslash}X>{\hsize=0.9\hsize\raggedright\arraybackslash}X@{}}
        \toprule
        \textbf{FAIR Requirement} & \textbf{SAPS conformance} \\
        \midrule
        \multicolumn{2}{@{}l}{\emph{Findable}} \\
        \textbf{F1} Data and metadata have globally unique and persistent identifiers\newline
        \textbf{F2} Data is described with rich metadata\newline
        \textbf{F3} Metadata clearly includes the identifier of the data it describes\newline
        \textbf{F4} Data and metadata are registered or indexed in a searchable resource
        & \textbf{F1} See the \texttt{name} field. Data is cached in JSON by digests.\newline
        \textbf{F2} See Table \ref{tab:structure}.\newline
        \textbf{F3} Metadata is organized by \texttt{name} fields.\newline
        \textbf{F4} Metadata is programmatically collected from the source code into JSON. \\
        \midrule
        \multicolumn{2}{@{}l}{\emph{Accessible}} \\
        \textbf{A1} Data and metadata are retrievable by identifier using a standardized communications protocol\newline
        \textbf{A1.1} The protocol is open, free, and universally implementable\newline
        \textbf{A1.2} The protocol allows authentication and authorization where needed\newline
        \textbf{A2} Metadata remains accessible even if the data is no longer available
        & \textbf{A1} Datasets are accessible via original documented sources.\newline
        \textbf{A1.1} The code is open source on GitHub~\cite{saps_github_2026}, and each release is archived on Zenodo~\cite{ahrens_sparsearrayprogrammingsuitesparsearrayprogrammingsuite_2026}.\newline
        \textbf{A1.2} N/A.\newline
        \textbf{A2} The manifest and metadata files are separate objects from the data itself. \\
        \midrule
        \multicolumn{2}{@{}l}{\emph{Interoperable}} \\
        \textbf{I1} Data and metadata use a formal, accessible, and shared language for knowledge representation\newline
        \textbf{I2} Data and metadata use vocabularies that follow FAIR principles\newline
        \textbf{I3} Data and metadata include qualified references to other data and metadata
        & \textbf{I1} The Python Array API is a shared language for processing array data. Tensor data is stored using Binsparse in HDF5 files for efficient parsing. JSON is a standard metadata format.\newline
        \textbf{I3} See the \texttt{references} field. \\
        \midrule
        \multicolumn{2}{@{}l}{\emph{Reusable}} \\
        \textbf{R1} Data and metadata are richly described with accurate and relevant attributes\newline
        \textbf{R1.1} Data and metadata are released with a clear usage license\newline
        \textbf{R1.2} Data and metadata include detailed provenance\newline
        \textbf{R1.3} Data and metadata meet relevant community standards
        & \textbf{R1.1} Our code is MIT licensed, and dataset licenses are recorded.\newline
        \textbf{R1.2} See the \texttt{authors} and \texttt{references} fields.\newline
        \textbf{R1.3} Our \texttt{contributing} guide states adherence to the Python code of conduct \cite{noauthor_python_nodate}, and contains clear guidelines for contributing benchmarks. \\
        \bottomrule
    \end{tabularx}
    \end{minipage}
\end{table}

We are committed to preserving and annotating our benchmark to serve as a useful resource to the research community \cite{ahrens_sparsearrayprogrammingsuitesparsearrayprogrammingsuite_2026}. This includes providing detailed metadata for each benchmark, generator, and dataset, ensuring that the information is easily accessible and reusable. The benchmark is what contains the timed kernel, the generator builds the inputs for the kernel, and the dataset is the source that the generator builds from. Generators create a \texttt{DataInstance} object to pass to a benchmark, simply a collection of input tensors and metadata as well as reference tensors and metadata to be used for verification. Licenses for all generators are recorded, and allow us to rehost our data collection on Zenodo~\cite{saps_zenodo_2026}. Table \ref{tab:structure} describes the structure of each component, together with the associated metadata fields.

\section{The Benchmarks}
\label{sec:benchmarks}
Though we selected problems by stratifying across general domains, our benchmark focuses on automatic program optimization, and we present our benchmarks in order of their computational characteristics.
We classify sparse benchmarks into one of \NumCharacters{} computational motifs.
\begin{enumerate}
  \item \textbf{Iterative Algorithms with Fixed Sparsity} (\autoref{sec:iterative-fixed}): Classic sparse applications like iterative solvers typically involve the repeated application of a fixed sparsity pattern, where the structure of the sparse matrices remains constant across iterations.
  \item \textbf{Iterative Algorithms with Dynamic Sparsity} (\autoref{sec:iterative-dynamic}): Some applications include sparse-sparse interactions that change the sparsity pattern, such as Markov clustering.
  \item \textbf{Semiring Fixpoints with Dynamic Sparsity} (\autoref{sec:semiring-fixpoints}):
  Graph algorithms are a special case of the above, where the properties of the algorithm and the fact that it is a fixpoint enable unique optimization opportunities, such as masking between iterations.
    \item \textbf{Numeric Tensor Networks} (\autoref{sec:numeric-tensor-networks}):
  In scientific applications such as computational chemistry, sparse numeric tensors are used to represent complex physical phenomena, such as electron correlation or molecular interactions.
  \item \textbf{Boolean Tensor Networks} (\autoref{sec:boolean-tensor-networks}):
  Boolean tensor networks appear in logical or combinatorial problems, such as subgraph matching or model counting.
  \item \textbf{Feed-Forward Pipelines} (\autoref{sec:feed-forward-pipelines}):
  We include this class of applications for which there is a single pass through a fixed sequence of sparse and dense operations with no iteration to amortize over, such as in a pruned feed-forward neural network.
\end{enumerate}

\subsection{Iterative Algorithms with Fixed Sparsity}
\label{sec:iterative-fixed}

Classic sparse benchmarks like SparseBench \cite{noauthor_sparsebench_nodate} focus heavily on the category of sparse iterative solvers, where the primary computational workload consists of repeated sparse matrix-vector multiplications (SpMVs) and vector updates. Beyond solvers, several graph algorithms such as PageRank or graph convolutional networks have similar structure. Even time-stepping algorithms such as ODEs and DAEs spend most of their time multiplying the same matrix with a dense vector. These kernels reward heavy pre-processing on the input sparse matrix due to its repeated use \cite{langr_evaluation_2016}. Common optimizations to apply include blocking \cite{vuduc_oski:_2005, vuduc_fast_2005}, reordering \cite{li_efficient_2019, abubaker_spatiotemporal_2019, chen_corder_2021}, reordering + blocking \cite{catalyurek_fine-grain_2001}, partitioning \cite{abubaker_spatiotemporal_2019, karypis_fast_1998, catalyurek_fine-grain_2001}, or compression-based optimizations \cite{yan_csrrv_2022, ferragina_improving_2022}.

However, there are only so many iterations within an iterative solver over which
to amortize the initial optimizations, and the benefits of heavy pre-processing
can diminish if the number of iterations is limited. Therefore, there has also
been focus on reducing the cost of such pre-processing and optimization itself
\cite{ahrens_fill_2018, langr_evaluation_2016}. We feel this trade-off between
the optimization and execution stages is under-investigated in real-world
scenarios. One goal of research question \ref{rq:optimization} is to evaluate
how well optimizations of various frameworks might pay off later in a realistic
setting.

The paragraphs below summarize the benchmarks in this section. We pay special attention to the effect of floating-point associativity and errors in the results presented, with correctness bounds that allow reassociation and even lower precision during the solve itself, so long as the tolerance check is computed in IEEE-754 double precision \cite{noauthor_ieee_2018}.


\paragraph[AMG-Preconditioned Conjugate Gradients]{AMG-Preconditioned Conjugate Gradients~\cite{bell2022pyamg,olson2015algebraic}}
Solves sparse symmetric positive definite linear systems with conjugate gradient, preconditioned by a smoothed-aggregation algebraic-multigrid two-level V-cycle. The coarse operator is formed with the Galerkin triple product $R^\top A P$, where $R$ and $P$ are narrow, all sparse matrices. \textit{84 datasets:} SuiteSparse matrices labeled with the ``XX Problem'' kind, indicating they represent a linear system, which converged to tolerance within 100 iterations~\cite{bell2022pyamg,olson2015algebraic}. \textit{Correctness:} The solver stops once the residual $\|b - Ax\|$ drops below a tolerance, so we check that the result passes the same test under any floating-point reassociation~\cite[(2.6)]{higham_accuracy_1993}.

\paragraph[Block Jacobi-Preconditioned Conjugate Gradients]{Block Jacobi-Preconditioned Conjugate Gradients~\cite{hegland1992block,barrett1994templates}}
Solves sparse symmetric positive definite linear systems with conjugate gradient, preconditioned by a block-diagonal Jacobi update, where Cholesky factors of each block are given. Triangular solves over block-diagonal matrices form the preconditioning step. \textit{94 datasets:} SuiteSparse matrices labeled with the ``XX Problem'' kind, indicating they represent a linear system, which converged to tolerance within 100 iterations~\cite{hegland1992block,barrett1994templates}. \textit{Correctness:} The solver stops once the residual $\|b - Ax\|$ drops below a tolerance, so we check that the result passes the same test under any floating-point reassociation~\cite[(2.6)]{higham_accuracy_1993}.

\begin{wrapfigure}{R}{0.5\textwidth}
\vspace{-\baselineskip}
\begin{lstlisting}[style=wrapstyle,language=Python]
def benchmark(self, xp, meta, A, b, x):
    ...
    while it < max_iter:
        Ap = A @ p
        alpha = rr / xp.vecdot(p, Ap)[()]
        x = x + alpha * p
        r = r - alpha * Ap
        new_rr = xp.vecdot(r, r)[()]
        ...
        beta = new_rr / old_rr
        p = r + beta * p
    return x
\end{lstlisting}
\captionof{lstlisting}{Conjugate gradient, excerpted from SAPS.}
\label{lst:cg}
\end{wrapfigure}

\paragraph[Conjugate Gradient (CG)]{Conjugate Gradient (CG)~\cite{saad2003iterative}}
Solves sparse symmetric positive definite linear systems with the conjugate gradient iteration, repeatedly updating the solution vector along search directions that are conjugate to each other. Each iteration performs one sparse matrix-vector multiplication, plus vector updates and norms. \textit{157 datasets:} SuiteSparse matrices labeled with the ``XX Problem'' kind, indicating they represent a linear system, which converged to tolerance within 100 iterations. \textit{Correctness:} The solver stops once the residual $\|b - Ax\|$ drops below a tolerance, so we check that the result passes the same test under any floating-point reassociation~\cite[(2.6)]{higham_accuracy_1993}.

\paragraph[Generalized Minimal Residual (GMRES)]{Generalized Minimal Residual (GMRES)~\cite{barrett1994templates,dongarra_iterative_2001}}
Solves sparse non-symmetric linear systems with the Generalized Minimal Residual (GMRES) method. It minimizes the residual using dense least squares over a basis formed from an iteratively expanding subset of the Krylov subspace. \textit{222 datasets:} SuiteSparse matrices labeled with the ``XX Problem'' kind, indicating they represent a linear system, which converged to tolerance within 50 iterations~\cite{barrett1994templates}. \textit{Correctness:} The solver stops once the residual $\|b - Ax\|$ drops below a tolerance, so we check that the result passes the same test under any floating-point reassociation~\cite[(2.6)]{higham_accuracy_1993}.

\paragraph[Jacobi]{Jacobi~\cite{cockayne2021probabilistic}}
Solves diagonally dominant linear systems with the Jacobi iterative method. Repeatedly updates $x$ with the residual divided by the diagonal of $A$. Jacobi steps are typically cheap, and have fewer dependencies between iterations than CG. \textit{86 datasets:} SuiteSparse matrices labeled with the ``XX Problem'' kind, indicating they represent a linear system, which converged to tolerance within 1000 iterations. \textit{Correctness:} The solver stops once the residual $\|b - Ax\|$ drops below a tolerance, so we check that the result passes the same test under any floating-point reassociation~\cite[(2.6)]{higham_accuracy_1993}.

\paragraph[Jacobi-Preconditioned Conjugate Gradients]{Jacobi-Preconditioned Conjugate Gradients~\cite{hegland1992block,barrett1994templates}}
Solves sparse symmetric positive definite linear systems with conjugate gradient, preconditioned by a block-diagonal Jacobi update, where Cholesky factors of each block are given as benchmark inputs, and triangular solves are used for each block. \textit{155 datasets:} SuiteSparse matrices labeled with the ``XX Problem'' kind, indicating they represent a linear system, which converged to tolerance within 100 iterations~\cite{hegland1992block,barrett1994templates}. \textit{Correctness:} The solver stops once the residual $\|b - Ax\|$ drops below a tolerance, so we check that the result passes the same test under any floating-point reassociation~\cite[(2.6)]{higham_accuracy_1993}.

\paragraph[Least Squares (LSQR)]{Least Squares (LSQR)~\cite{paige1982lsqr,orban2015pykrylov}}
Solves least-squares problems to minimize the $\ell_2$-norm of the residual with the LSQR method. This method works even for rectangular and ill-conditioned systems. Each iteration requires only two sparse matrix-vector multiplications (SpMVs). \textit{12 datasets:} SuiteSparse matrices labeled with the ``Least Squares Problem'' kind, indicating they represent a linear system, which converged to tolerance within 1000 iterations~\cite{paige1982lsqr,orban2015pykrylov}. \textit{Correctness:} LSQR stops on either of Paige and Saunders' tests, a small residual $\|b - Ax\|$ or a small gradient $\|A^\top(b - Ax)\|$~\cite{paige1982lsqr}, so we check that the result passes one of them under any floating-point reassociation~\cite[(2.6)]{higham_accuracy_1993}.

\paragraph[Linear Programming (LP) Simplex]{Linear Programming (LP) Simplex~\cite{contributors2024revised,sayhitosandy2020simplex,dantzig1954product,bartels1969simplex}}
The revised simplex method solves standard-form linear programs $\min c^\top x$ subject to $A x = b$ and $x \ge 0$, moving between basic feasible solutions while maintaining and updating a basis inverse rather than a full tableau. \textit{28 datasets:} SuiteSparse matrices labeled from the ``LPnetlib'' group, indicating they represent a linear system, which converged to tolerance within 100 iterations~\cite{davis_university_2011,gay1985electronic}. \textit{Correctness:} Optimal solutions need not be unique, so instead of comparing solutions we check that the solver's status agrees with SciPy's (unless it hits its iteration limit), and that a solution reported optimal satisfies $Ax = b$ and $x \ge 0$ and attains SciPy's optimal objective, each to within $10^{-6}$.


\paragraph[Connected Components]{Connected Components~\cite{graph_algos_in_la}}
Computes the weakly connected components of a directed graph by fixpoint label propagation. Each vertex takes the minimum label among itself and its neighbors, a matrix-vector product in the $(\min,\mathrm{second})$ semiring. \textit{68 datasets:} Boolean adjacency of SNAP graphs, with random sources as chosen by GAP~\cite{beamer_gap_2017,leskovec2016snap}. \textit{Correctness:} Component labels are deterministic, so we check them exactly.

\paragraph[Differential-Algebraic Equation (DAE) Backward Differentiation Formula (BDF)]{Differential-Algebraic Equation (DAE) Backward Differentiation Formula (BDF)~\cite{davis_university_2011,burkardt2022bdf}}
Solves differential-algebraic equations (DAEs) with the backward differentiation formula (BDF), where the derivative update at each step is given by solving a linear system whose triangular factors are passed in as benchmark inputs. \textit{67 datasets:} SLICOT models with an explicit $E$ matrix and SuiteSparse model reduction problems, as descriptor systems $E \frac{dx}{dt} = Ax + Bu$ with a constant input $u$, writing second-order systems $M \frac{d^2x}{dt^2} + D \frac{dx}{dt} + Kx = Bu$ in first-order form. Implicit DAE steps solve linear systems built from residual Jacobians~\cite{chahlaoui2002slicot,davis_university_2011}. \textit{Correctness:} Each step solves its implicit equation through the given LU factors, so we check that the derivatives are backward differences of the states and that each step satisfies the descriptor system up to the rounding error of that solve under any floating-point reassociation~\cite[(2.6)]{higham_accuracy_1993}.

\paragraph[Finite Difference 1D/2D]{Finite Difference 1D/2D~\cite{laurel2025synthesizing}}
Integrates nonlinear hyperbolic PDEs with the Lax--Friedrichs method. In one dimension, the update rule is $u_i^{n+1} = \frac{1}{2}(u_{i+1}^n + u_{i-1}^n) - \frac{\Delta t}{2 \Delta x} \left(f(u_{i+1}^n) - f(u_{i-1}^n)\right)$, where $f$ is the flux. The stencil update is stored as a banded sparse matrix. \textit{6 datasets:} Three standard flux functions, the Burgers flux $f(u) = \frac{1}{2} u^2$, the Buckley-Leverett flux $f(u) = \frac{u^2}{u^2 + \frac{1}{4}(1 - u)^2}$, and a simple advection flux $f(u) = u$, with a variety of initial conditions~\cite{davis_university_2011}. \textit{Correctness:} Each step adds only a few terms per grid point, so we recompute every step's update from the framework's previous state and check that the two agree to within $10^{-12}$.

\paragraph[Graph Convolutional Network (GCN) Backward]{Graph Convolutional Network (GCN) Backward~\cite{yan2024scorch,hu2020open,hsiao2024derivation}}
Trains the same two-layer GCN by gradient descent on a mean squared error loss, with hand-written derivatives for the backward pass. Each iteration runs the forward pass, propagates the gradient back through the graph by multiplying with $\hat{A}^\top$, masks it by the ReLU, and updates the weights and biases. \textit{2 datasets:} Real-world node features, graph structure, and labels from the same two Open Graph Benchmark graphs~\cite{yan2024scorch,hu2020open,hsiao2024derivation}. \textit{Correctness:} Training stops once the loss falls below a fraction of its initial value, so we check that the final loss passes the same test, allowing 8 standard deviations of float32 rounding error~\cite{higham_new_2019}.

\paragraph[ODE Integrators: Forward Euler, Backward Euler, Fourth-Order Runge-Kutta (RK4)]{ODE Integrators: Forward Euler, Backward Euler, Fourth-Order Runge-Kutta (RK4)}
Integrates ordinary differential equations (ODEs) with Forward Euler, Backward Euler, and fourth-order Runge-Kutta (RK4) updates, using sparse operations. \textit{36 datasets:} SLICOT and SuiteSparse model-reduction examples, which provide realistic linear dynamical systems $E \frac{dx}{dt} = Ax + Bu$; we use only those whose $E$ matrix is the identity, so $\frac{dx}{dt} = Ax + Bu$, with a constant input $u$. We also provide a custom chemical engineering example, the \textit{Brusselator}, an oscillating autocatalytic reaction, here diffusing across a periodic $100 \times 100$ grid: $\frac{d}{dt}[X] = [A] + [X]^2[Y] - [B][X] - [X]$ and $\frac{d}{dt}[Y] = [B][X] - [X]^2[Y]$ stored with diffusion terms as a sparse matrix~\cite{chahlaoui2002benchmark,davis_university_2011}. \textit{Correctness:} Each step depends only on the previous state, so we recompute every step from the framework's previous state and check that the two agree under any floating-point reassociation~\cite[(2.6)]{higham_accuracy_1993}.

\paragraph[PageRank]{PageRank~\cite{graph_algos_in_la,contributors2025page,brin1998anatomy}}
Ranks vertices by influence, repeatedly setting each vertex's rank to the sum of its neighbors' ranks, each divided by that neighbor's out-degree. Each iteration is a sparse matrix-vector product, so PageRank behaves like an iterative solver applied to a graph. \textit{67 datasets:} 0-1 adjacency of SNAP graphs. \textit{Correctness:} PageRank stops at a tolerance or an iteration limit, so we check that the ranks are nonnegative, sum to one, and lie within the $\ell_1$ error bound of that truncated power iteration from the reference ranks.

\subsection{Iterative Algorithms with Dynamic Sparsity}
\label{sec:iterative-dynamic}

In some unique iterative algorithms, such as Markov Clustering, a sparse-sparse multiplication or a threshold operator may make things sparse. In this motif, we've chosen to include sparsity arising from spatial proximity, such as in particle simulations where particles only interact with nearby particles, or locality-sensitive hashing where points only interact with other points that hash to the same location. In these applications, array values may determine when outputs will be sparse, such as in HipMCL \cite{azad_hipmcl_2018}, where only the largest outputs of the matrix multiplication are kept. A powerful optimization is to fuse the filtering operation (in this case, a threshold) with the matrix multiplication, and process it in blocks. Solutions which can handle a wide variety of unpredictable sparse and dense operators will perform better on these datasets.


\paragraph[Johnson-Lindenstrauss (JL) k-Means]{Johnson-Lindenstrauss (JL) k-Means~\cite{boutsidis2010random}}
Uses a sparse Johnson-Lindenstrauss (JL) random projection to reduce the dimensionality of the data before applying k-means clustering. The k-means clustering step involves a standard iterative assignment and centroid update procedure, but the selection of cluster centers involves sparse mask operations and one-hot vectors. \textit{3 datasets:} MNIST and Fashion-MNIST images and goodbooks-10k user ratings, each clustered whole into $k = 10$ clusters~\cite{lecun1998gradient,xiao2017fashion,grover2020mnist,zajac2017goodbooks}. \textit{Correctness:} $k$-means has many local optima, so we check that the clustering costs at most 1\% more than the reference clustering.

\needspace{16\baselineskip}
\begin{wrapfigure}{R}{0.5\textwidth}
\vspace{-\baselineskip}
\begin{lstlisting}[style=wrapstyle,language=Python]
def benchmark(self, xp, meta, graph, inv_deg):
    ...
    M = (graph + loop * xp.eye(n)) * inv_deg
    for i in range(iterations):
        prev = M
        E = xp.matmul(M, M)
        top = xp.max(E, axis=0)
        E = E * ((E >= threshold)
                 | ((E == top) & (E > 0)))
        I = E * E
        M = I / xp.sum(I, axis=0)
        if xp.all(xp.abs(M - prev) <= tol):
            break
    return M
\end{lstlisting}
\captionof{lstlisting}{Markov clustering with expansion and inflation factors of 2, simplified from SAPS.}
\label{lst:mcl}
\end{wrapfigure}

\paragraph[Markov Clustering (MCL)]{Markov Clustering (MCL)~\cite{graph_algos_in_la,allard2018markov,azad_hipmcl_2018}}
Clusters a graph by simulating random walks that distribute probability mass across vertices. Repeated squaring spreads probability faster but densifies the matrix, so matrices are pruned after each product and probabilities are renormalized. \textit{56 datasets:} 0-1 adjacency of SNAP graphs~\cite{graph_algos_in_la,allard2018markov,azad_hipmcl_2018}. \textit{Correctness:} Inputs are rounded to multiples of $2^{-26}$ and re-rounded after each product, so sums of probabilities are exact in any order for graphs of up to $2^{26}$ vertices, and we check the clusters exactly.

\paragraph[Particle Simulation]{Particle Simulation~\cite{staff2020particle}}
Simulates the behavior of particles in a system, integrating their positions and velocities over time based on the forces acting on them. We use a simple gravitational force model with a cutoff range and softening factor. The cutoff makes the interaction between particles sparse. We scatter particles into buckets, then interact only with particles in neighboring buckets using a sparse stencil. \textit{6 datasets:} \emph{CS267}: randomly initialized particle positions and velocities, with repulsive (electrostatic) forces between particles; \emph{Lyon}: dense pedestrian crowds from the 2022 Festival of Lights in Lyon, as real-world 2D interaction data; and \emph{NEMO}: Plummer spheres and a Milky Way/Andromeda collision generated with the NEMO stellar dynamics toolbox, under softened Newtonian gravity~\cite{staff2025cs,staff2023cs,dufour2024dense,dufour2025dense,teuben1995stellar,plummer1911problem,kuijken1995nearly,dubinski1996using}. \textit{Correctness:} Forces ramp linearly to zero over the last 5\% of the cutoff radius, so they stay continuous as pairs move out of range, and we check that every position and velocity lies within interval bounds that contain every float64 evaluation of the simulation under any floating-point reassociation or fused multiply-add~\cite[(2.6)]{higham_accuracy_1993}.

\paragraph[SimHash Approximate Nearest Neighbor (ANN)]{SimHash Approximate Nearest Neighbor (ANN)~\cite{charikar2002similarity,bawa2005lsh,aumuller2019puffinn,contributors2025random,murray2023randomized}}
Matches SimHash signatures across LSH tables on a shrinking prefix of signs until enough candidates are found, then ranks them by cosine distance in the original space. Similar to an LSH forest approach, candidates are collected from decreasing distance scales. Each step scatters query data points into different array positions, and intersects array positions with sparse-sparse multiplication. A sparse array of candidate pairs masks a dense distance computation to compute true candidates. \textit{6 datasets:} MNIST and Fashion-MNIST images, with their training and test splits as the data and query sets, and goodbooks-10k user ratings, queried against themselves, each hashed with both dense Gaussian and sparse random projections~\cite{charikar2002similarity,lecun1998gradient,xiao2017fashion,achlioptas2003database,zajac2017goodbooks}. \textit{Correctness:} SimHash search is approximate, so we check that at least 90\% of the returned neighbors are no farther than the reference search's $k$-th nearest neighbor.

\subsection{Semiring Fixpoints with Dynamic Sparsity}
\label{sec:semiring-fixpoints}

Graphs are powerful data structures capable of modeling data across diverse domains. Various graph algorithms have been developed for practical tasks such as route optimization in transportation, web page ranking, fraud detection in financial networks, and reachability analysis in program verification. Several graph algorithms can be cast in linear algebraic terms to capitalize on high-performance sparse frameworks~\cite{graph_algos_in_la}. The LAGraph library~\cite{lagraph} implements several algorithms using the SuiteSparse:GraphBLAS framework~\cite{suitesparse_graphblas}. The growing adoption of linear-algebraic algorithms for sparse graph processing motivates the inclusion of our third computational motif: Semiring Fixpoints with Dynamic Sparsity. We consider this to be a special case of the previous section, since so many optimizations can be implemented for fixpoints over semirings. For example, in Bellman-Ford, active-set optimizations allow implementations to skip updates for distances that haven't changed~\cite{moore_shortest_1959}, and in BFS, push-pull iteration is required to optimize which mask (the visited mask or the frontier) should be used to mask computation~\cite{yang_implementing_2018}.

Applications in this category present several opportunities for optimization. Though it is a challenge to track or estimate the sparsity of operands at each step of computation, sparsity patterns interact in predictable, constrained map-reduce patterns within each step. Because the fixpoint algorithms are logical, masks can carry between loops, and the sparsity of operands may change slowly, as in the case of BFS. This motif also contains several sparse-sparse interactions, such as in multi-source BFS or Floyd-Warshall. Optimizers must be able to make quick decisions as sparsity changes over the course of the fixpoint iteration.


\paragraph[Bellman-Ford]{Bellman-Ford~\cite{graph_algos_in_la}}
Computes single-source shortest paths by repeatedly relaxing a dense distance vector. Each relaxation ``multiplies'' the distances by the adjacency matrix of edge lengths in the $(\min,+)$ semiring. \textit{680 datasets:} SNAP graphs, with random sources and random 1--255 weights as chosen by GAP~\cite{beamer_gap_2017}. \textit{Correctness:} Weights are random integers from 1 to 255, so float64 path lengths are exact in any summation order and we check distances exactly. This allows ``active set'' optimizations, which relax only the neighbors of vertices whose distances changed.

\paragraph[Betweenness Centrality]{Betweenness Centrality~\cite{matta2019comparing,graph_algos_in_la}}
Computes betweenness centrality with Brandes' algorithm. The first phase counts the shortest paths, adding up the path counts of each vertex's parents with a $(+,*)$ semiring multiplication. The second phase counts how often each vertex appears on other shortest paths. \textit{1088 datasets:} 0-1 adjacency of SNAP graphs, with random sources as chosen by GAP~\cite{beamer_gap_2017}: 16 trials per graph of four sources each. \textit{Correctness:} Path counts grow quickly, but every floating-point value stays positive, so for graph diameter $D$ and maximum degree $d$ we check scores to a relative error of $3dD^2\epsilon$~\cite[(2.6)]{higham_accuracy_1993}.

\begin{wrapfigure}{R}{0.5\textwidth}
\vspace{-\baselineskip}
\begin{lstlisting}[style=wrapstyle,language=Python]
def benchmark(self, xp, meta, edges):
    ...
    while frontier_count > 0:
        level = xp.where(frontier, level_idx, level)
        visited = xp.logical_or(visited, frontier)
        frontier = xp.einsum(
          "frontier[j] += edges[i,j] * frontier[i]",
          edges=edges, frontier=frontier)
        frontier = xp.logical_and(
            frontier, xp.logical_not(visited))
        frontier_count = xp.sum(frontier)
        level_idx += 1
    return level
\end{lstlisting}
\captionof{lstlisting}{Breadth-first search, excerpted from SAPS.}
\label{lst:bfs}
\end{wrapfigure}

\paragraph[Breadth-First Search (BFS)]{Breadth-First Search (BFS)~\cite{graph_algos_in_la}}
Computes a breadth-first traversal by iteratively expanding a visited vertex set. Each step multiplies a Boolean frontier vector by the adjacency matrix in the $(\lor,\land)$ semiring, masked by the visited set. \textit{680 datasets:} Boolean adjacency of SNAP graphs, with random sources as chosen by GAP~\cite{beamer_gap_2017}. \textit{Correctness:} Visit levels are deterministic, so we check them exactly. This allows push-pull optimizations, which trade filtering the frontier for filtering the visited set.

\paragraph[FastSV]{FastSV~\cite{fast_sv}}
Computes connected components with FastSV, which improves on the Shiloach-Vishkin algorithm by tracking parents and adding heuristics, such as fast-forwarding labels to those of grandparents. \textit{68 datasets:} Symmetrized Boolean adjacency of SNAP graphs, with random sources as chosen by GAP~\cite{beamer_gap_2017}. \textit{Correctness:} Component labels are deterministic, so we check them exactly.

\paragraph[Floyd-Warshall]{Floyd-Warshall~\cite{graph_algos_in_la}}
Computes bounded-hop all-pairs shortest paths by squaring the distance matrix in the $(\min,+)$ semiring. \textit{68 datasets:} SNAP graphs, with random 1--255 weights as chosen by GAP~\cite{beamer_gap_2017}. A degree bound limits squarings to keep density below 1\%. \textit{Correctness:} Weights are random integers from 1 to 255, so float64 path lengths are exact in any summation order and we check distances exactly.

\paragraph[Multi-Source Breadth-First Search (MS-BFS)]{Multi-Source Breadth-First Search (MS-BFS)~\cite{graph_algos_in_la,then2014more}}
Computes breadth-first search from each of several source vertices at once. Batching many searches into one traversal is how graph analytics such as betweenness centrality, closeness centrality, and all-pairs reachability amortize work over sources. \textit{68 datasets:} Boolean adjacency of SNAP graphs, with 16 random sources as chosen by GAP~\cite{beamer_gap_2017}. \textit{Correctness:} Visit levels are deterministic, so we check them exactly. This allows changing the frontier's format as its sparsity changes.

\paragraph[Multi-Source Shortest Paths (MSSP)]{Multi-Source Shortest Paths (MSSP)~\cite{graph_algos_in_la}}
Computes shortest paths from a list of source vertices to every vertex in a directed graph by repeated $(\min,+)$ relaxation of a source-by-vertex distance matrix. \textit{66 datasets:} SNAP graphs, with 16 random sources and random 1--255 weights as chosen by GAP~\cite{beamer_gap_2017}. \textit{Correctness:} Weights are random integers from 1 to 255, so float64 path lengths are exact in any summation order and we check distances exactly. This allows ``active set'' optimizations, which turn each relaxation into a sparse-sparse matrix product.

\paragraph[Transitive Closure]{Transitive Closure~\cite{graph_algos_in_la}}
Computes bounded-hop reachability by squaring the adjacency matrix in the $(\lor,\land)$ semiring. \textit{68 datasets:} Boolean adjacency of SNAP graphs. A degree bound limits squarings to keep density below 1\%. \textit{Correctness:} Reachability is deterministic, so we check it exactly.

\paragraph[Transitive Reduction]{Transitive Reduction~\cite{dibella_2d}}
Iteratively reduces a distance matrix, following the diBELLA reduction step: an edge is dropped when a path of two other edges is shorter. Each iteration finds the shortest two-hop paths with a sparse matrix product in the $(\min,+)$ semiring. \textit{65 datasets:} SNAP graphs, with random 1--255 weights as chosen by GAP~\cite{beamer_gap_2017}. \textit{Correctness:} Weights are random integers from 1 to 255, so float64 path lengths are exact and we check the reduced matrix exactly.

\subsection{Numeric Tensor Networks}
\label{sec:numeric-tensor-networks}

Tensor networks are systems of many (up to 100s of) tensors, which are to be combined in a single reduction step. They have applications in quantum computing \cite{li_qasmbench_2023}, computational chemistry and computational physics \cite{purvis1982full}, and data science \cite{kolda_tensor_2009}.

Tensor networks pose a challenging optimization problem. Not only do tensor networks take exponential time to compute \cite{schindler_algorithms_2020, gray_hyperoptimized_2024}, but it is also NP-hard to optimize that computation in the dense case \cite{staudt_improved_2024}. The problem is even more challenging in the sparse case because in addition to considering the shapes of tensors, one must also consider the ways in which the tensors interact at each contraction step. Several systems have been developed for the problem, such as TCE \cite{valiev_nwchem_2010}, ITensor~\cite{itensor}, or Cyclops \cite{solomonik_cyclops_2013}. However, few focus on sparse contraction ordering.

One aspect of what makes tensor networks so challenging is that materialization of intermediates can become prohibitively expensive, and multiple sparse tensors must be combined at once to achieve full performance \cite{kjolstad_taco_2017}. For example, when computing an MTTKRP $D_{ij} = \sum A_{ikl}B_{kj}C_{lj}$, materialization of any pair of individual sparse inputs may be more expensive than computing the whole expression in one go. Frameworks must be able to fuse expressions and propagate sparsity information across the networks.


\begin{wrapfigure}{R}{0.5\textwidth}
\vspace{-\baselineskip}
\begin{lstlisting}[style=wrapstyle,language=Python]
def benchmark(self, xp, meta, X, A, B, C):
    max_iter = meta["max_iter"]
    for _iteration in range(max_iter):
        # Update A
        mttkrp_result = xp.einsum(
            "mttkrp_result[i, r] += X[i, j, k]"
            " * B[j, r] * C[k, r]",
            X=X, B=B, C=C)
        CtC = xp.einsum(
            "CtC[r, s] += C[k, r] * C[k, s]", C=C)
        BtB = xp.einsum(
            "BtB[r, s] += B[j, r] * B[j, s]", B=B)
        G = xp.multiply(CtC, BtB)
        G_pinv = xp.linalg.pinv(G)
        A = xp.matmul(mttkrp_result, G_pinv)
        ...
\end{lstlisting}
\captionof{lstlisting}{3D CP-ALS, excerpted from SAPS. \texttt{B} and \texttt{C} are updated the same way.}
\label{lst:cpals}
\end{wrapfigure}

\paragraph[Canonical Polyadic Alternating Least Squares (CP-ALS) 3D/4D/5D]{Canonical Polyadic Alternating Least Squares (CP-ALS) 3D/4D/5D~\cite{kolda_tensor_2009,ahrens2025cs,contributors2025tensorly}}
Computes the canonical polyadic (CP) decomposition of an $N$-dimensional tensor $X$ with alternating least squares (ALS), factoring it into factor matrices such that, in 3D, $X_{ijk} \approx \sum_{r} \lambda_r A_{ir} B_{jr} C_{kr}$, where $\lambda$ are the weights. Follows the standard CP-ALS algorithm, repeatedly updating each factor matrix with least squares fits. \textit{12 datasets:} Tensors from FROSTT, the Formidable Repository of Open Sparse Tensors and Tools~\cite{smith_frostt_2017}. \textit{Correctness:} Decompositions are not unique, and low-rank CP explains little of these tensors, so we check that the fit $1 - \|X - Y\|^2/\|X\|^2$ is at least 90\% of that of a float64 reference run from the same initial factors, without expanding the model $Y$, under any floating-point reassociation~\cite[(2.6)]{higham_accuracy_1993}.

\paragraph[Coupled Cluster Singles and Doubles (CCSD)]{Coupled Cluster Singles and Doubles (CCSD)~\cite{purvis1982full,solomonik2014massively}}
Coupled cluster singles and doubles (CCSD) computes ground-state energies of molecular systems, and is one of the most accurate and widely used methods in quantum chemistry. The benchmark computes the $T_1$ and $T_2$ amplitudes. The two-electron integral tensors are antisymmetric, so roughly 3/4 of their entries are redundant. \textit{2 datasets:} The random input generator from Cyclops, with $D_{2h}$ point-group symmetry (block sparsity) applied to the input tensors, for systems of 16 occupied and 48 virtual orbitals and of 24 occupied and 96 virtual orbitals, about the size of benzene in cc-pVDZ~\cite{purvis1982full,solomonik2014massively,stanton1991direct,contributors2026psi}. \textit{Correctness:} Each amplitude sums many products, so we bound every float64 evaluation of the kernel with ball (midpoint-radius interval) arithmetic under any floating-point reassociation~\cite[(2.6)]{higham_accuracy_1993} and check that each output lies within its bound.

\paragraph[Higher-Order Singular Value Decomposition (HOSVD) 3D/4D/5D]{Higher-Order Singular Value Decomposition (HOSVD) 3D/4D/5D~\cite{kolda_tensor_2009,rustik2025harnessing,contributors2025tensorly}}
Computes the Higher-Order Singular Value Decomposition (HOSVD) of an $N$-dimensional tensor $X$, factorizing it into a core tensor $G$ and factor matrices such that, in 3D, $X_{ijk} \approx \sum_{pqr} G_{pqr} A_{ip} B_{jq} C_{kr}$. Uses the HOOI (Higher-Order Orthogonal Iteration) algorithm, repeatedly projecting the tensor onto the current factor matrices and updating them with the resulting SVDs. \textit{12 datasets:} Tensors from FROSTT, the Formidable Repository of Open Sparse Tensors and Tools~\cite{smith_frostt_2017}. \textit{Correctness:} Decompositions are not unique, so we check that the reconstruction error $\|X - Y\|$ is below a tolerance relative to $\|X\|$, without expanding the model $Y$, under any floating-point reassociation~\cite[(2.6)]{higham_accuracy_1993}.

\paragraph[Random Quantum Circuit (RQC) Statevector]{Random Quantum Circuit (RQC) Statevector}
Simulates a quantum circuit on an $n$-qubit state vector, applying each gate with the standard reshape and einsum pattern. \textit{7 datasets:} A small circuit of 10 qubits and one layer, and six circuits from QASMBench~\cite{li_qasmbench_2023}: \texttt{cat\_state\_n22}, \texttt{ghz\_state\_n23}, \texttt{multiplier\_n15}, \texttt{multiply\_n13}, \texttt{qec9xz\_n17}, and \texttt{qram\_n20}~\cite{contributors2025qasmbench}. \textit{Correctness:} Gates are unitary, so rounding errors never compound, and we check that the state vector lies within a 2-norm bound of the reference that holds under any floating-point reassociation within each gate~\cite[(2.6)]{higham_accuracy_1993}.

\subsection{Boolean Tensor Networks (Searching and Counting)}
\label{sec:boolean-tensor-networks}

Boolean tensor networks are a special case of the above, where tensors are Boolean and the network is logical. Networks like this have applications in databases \cite{park2020g}, graph algorithms \cite{lagraph}, and constraint satisfaction problems \cite{dudek_efficient_2020}.

Boolean networks have some special properties that permit more efficient solutions than in the general numerical case. First, they sometimes focus on finding single logical matches which satisfy formulas, permitting early exits from the search. Additionally, they are subject to constraint solving heuristics, such as splitting networks based on the unrolled values of a single tensor (equivalent to branching on a variable in model counting \cite{biere_chapter_2021}). These networks also don't need to store values, and can be compressed much more efficiently, utilizing bitmap-compression techniques \cite{lemire_roaring_2018}.


\paragraph[4-Clique Counting]{4-Clique Counting~\cite{low2017first,graph_algos_in_la}}
Counts 4-cliques as $\sum_{ijkl} A_{ij}A_{ik}A_{il}A_{jk}A_{jl}A_{kl}$ for a strictly upper-triangular adjacency matrix $A$. This is a cyclic query, so there is no easy way to factor or reorder it without substantially increasing intermediate memory. \textit{68 datasets:} Upper-triangular 0-1 adjacency of SNAP graphs~\cite{chen2024graphminer,leskovec2016snap,chen2020pangolin,chen2021sandslash}. \textit{Correctness:} Counts are integers, so we check them exactly. This allows filtering and iteration strategies such as worst-case optimal joins.

\paragraph[Model Counting]{Model Counting}
Counts the satisfying assignments of a SAT problem with a straightforward brute-force reduction to an einsum over the clauses, in which each variable is an index into a 0-1 vector~\cite{dudek_efficient_2020}. \textit{1368 datasets:} Track~1 formulas from the Model Counting Competition (MCComp) 2020--2024 instance archives~\cite{fichte_model_2025} with at most 30 variables and 450 clauses, most of them uniform random 3-SAT from SATLIB~\cite{fichte2021model}. \textit{Correctness:} Counts are integers, so we check them exactly against an independent count, made by compiling each formula to a sentential decision diagram with PySDD.

\paragraph[Subgraph Matching]{Subgraph Matching}
Counts the matches of small query graphs, or motifs, within a larger labeled graph. For example, $\sum_{ijk} \mathit{Coworkers}_{ij}\mathit{Friends}_{ik}\mathit{Friends}_{kj}$ counts the coworkers who share a friend. \textit{2201 datasets:} Four G-CARE graphs~\cite{park2020g}: \emph{Human}, a protein-protein interaction network for \emph{Homo sapiens}; \emph{AIDS}, molecules from the AIDS Antiviral Screen; \emph{LUBM80}, a synthetic university-domain ontology from the Lehigh University Benchmark; and \emph{YAGO}, a large ontology built from Wikipedia and WordNet. \textit{Correctness:} Counts are integers, so we check them exactly against the true counts published with G-CARE.

\paragraph[Tic-Tac-Toe Minimax]{Tic-Tac-Toe Minimax}
Determines the optimal move in a game of tic-tac-toe with the minimax algorithm, assuming optimal play. Our version is a single tensor program with no recursion. A batch of boards is stored in one tensor of shape $(N, 3, 3, 2)$, where $N$ indexes the boards, the middle axes are the 3-by-3 grid, and the final axis records whether each square holds an X or an O. Valid moves, win conditions, and optimal moves are found by masking and filtering similar tensors. Illegal moves are zeroed out, and their zeros propagate through the search tree. \textit{1 dataset:} An empty board, played 6 steps out. \textit{Correctness:} Minimax results are integers, checked exactly.

\begin{wrapfigure}{R}{0.5\textwidth}
\vspace{-\baselineskip}
\begin{lstlisting}[style=wrapstyle,language=Python]
def benchmark(self, xp, meta, A):
    triangles = xp.einsum(
        "S[] += A[i,j] * A[j,k] * A[i,k]", A=A)
    return xp.asarray(triangles)
\end{lstlisting}
\captionof{lstlisting}{Triangle counting, from SAPS.}
\label{lst:triangle}
\end{wrapfigure}

\paragraph[Triangle Counting]{Triangle Counting~\cite{low2017first,graph_algos_in_la}}
Counts triangles as $\sum_{ijk} A_{ij}A_{jk}A_{ik}$ for a strictly upper-triangular adjacency matrix $A$. This is a cyclic query, so there is no easy way to factor or reorder it without substantially increasing intermediate memory. \textit{68 datasets:} Upper-triangular 0-1 adjacency of SNAP graphs~\cite{chen2024graphminera,leskovec2016snap,chen2020pangolin,chen2021sandslash}. \textit{Correctness:} Counts are integers, so we check them exactly. This allows filtering and iteration strategies such as worst-case optimal joins.

\paragraph[Weighted Model Counting]{Weighted Model Counting}
Counts the total weight of the satisfying assignments of a SAT problem, given variable weights, typically probabilities, optionally projected onto a subset of the variables. \textit{4 datasets:} The small Track~2 (weighted) and Track~4 (projected weighted) formulas in the Model Counting Competition (MCComp) 2020--2024 instance archives~\cite{fichte_model_2025,fichte2021model}. \textit{Correctness:} Each weighted count sums one product of weights per (projected) model, so we check it against an independent PySDD count up to the rounding error of that sum under any floating-point reassociation~\cite[(2.6)]{higham_accuracy_1993}.

\subsection{Feed-Forward Pipelines}
\label{sec:feed-forward-pipelines}

Finally, we reach the last category of feed-forward pipelines, fixed-length application of operators, for example in neural networks \cite{frankle2018lottery} or image processing pipelines \cite{ragan-kelley_halide_2013}. Unlike tensor networks, which have homogeneous operators, these networks 
have a diversity of operators, like ReLU, divisions, or XOR. Many of these computations involve images, which can be losslessly compressed during computation \cite{donenfeld_unified_2022}, or pruned weights, which may be far less sparse ($\approx10\%$) than other applications. These pipelines often run on GPUs and may benefit from structured sparse instructions \cite{lasby_dynamic_2024}.


\paragraph[Graph Convolutional Network (GCN)]{Graph Convolutional Network (GCN)~\cite{yan2024scorch,hu2020open,kipf2016semi}}
Computes the forward pass of a two-layer graph convolutional network, $H = \mathrm{ReLU}(\hat{A} X W_1 + b_1)$ and $Y = \hat{A} H W_2 + b_2$, where $\hat{A}$ is the normalized adjacency matrix, $X$ holds the node features, and $W_i$ and $b_i$ are weights and biases. \textit{2 datasets:} Node features and normalized, undirected graph structure of two Open Graph Benchmark graphs: \emph{ogbn-arxiv}, a citation network of arXiv computer science papers; and \emph{ogbn-proteins}, a protein-protein association network, with averaged edge features as node inputs~\cite{yan2024scorch,hu2020open,kipf2016semi}. \textit{Correctness:} Inference runs in float32, so we check that each output lies within 8 standard deviations of its float64 reference, as predicted by probabilistic rounding error analysis~\cite{higham_new_2019}.

\paragraph[Lottery Ticket Hypothesis (LTH) Conv-2]{Lottery Ticket Hypothesis (LTH) Conv-2~\cite{frankle2018lottery,zhou2019deconstructing,polaki2026cifar,asano2021pass}}
Runs image classification inference with a convolutional neural network (CNN), pruned to sparsify the weights of each layer as in the Lottery Ticket Hypothesis (LTH)~\cite{frankle2018lottery}. The full network is translated from ONNX and inlined into a static Python function body. \textit{1 dataset:} The Conv-2 network of LTH~\cite{frankle2018lottery}, trained on CIFAR-10 with OpenLTH and iteratively pruned to 88\% zeros~\cite{polaki2026cifar}, classifying a batch of 1000 PASS photos~\cite{asano2021pass} downsampled to 32$\times$32, since CIFAR-10 has no license~\cite{zhou2019deconstructing}. \textit{Correctness:} Inference runs in float32, so we check that each output lies within 8 standard deviations of its float64 reference, as predicted by probabilistic rounding error analysis~\cite{higham_new_2019}.

\paragraph[Magnetic Resonance Imaging (MRI) Masked Edge Detection]{Magnetic Resonance Imaging (MRI) Masked Edge Detection~\cite{henry_compilation_2021,banerjee2016edge,yang2016sparse}}
Extracts edge voxels from a 3D brain MRI scan. The algorithm compares the image with lower and upper thresholds, intersects each resulting Boolean mask with a region of interest mask, and combines the two intersected masks with an XOR. This is done so that only voxels in the region of interest that fall between the thresholds are kept. \textit{4 datasets:} Four 3D brain MRI scans (T1-, T2-, and PD-weighted) from the IXI dataset, stored as int16 voxels, with thresholds at 75\% and 80\% of each scan's 99th-percentile voxel~\cite{henry_compilation_2021,banerjee2016edge,yang2016sparse,images2016ixi}. \textit{Correctness:} Thresholds and masks are Boolean maps, so we check the edge mask exactly against a NumPy reference.

\begin{wrapfigure}{R}{0.5\textwidth}
\vspace{-\baselineskip}
\begin{lstlisting}[style=wrapstyle,language=Python]
def benchmark(self, xp, meta, image,
              D_x, S_y, S_x, D_y, threshold):
    gx = D_x @ image @ S_y
    gy = S_x @ image @ D_y
    magnitude = xp.abs(gx) + xp.abs(gy)
    return magnitude > threshold
\end{lstlisting}
\captionof{lstlisting}{Sobel edge detection, from SAPS.}
\label{lst:sobel}
\end{wrapfigure}

\paragraph[Magnetic Resonance Imaging (MRI) Sobel Edge Detection]{Magnetic Resonance Imaging (MRI) Sobel Edge Detection~\cite{henry_compilation_2021,banerjee2016edge,yang2016sparse}}
In SAPS, the Sobel operator is the product of each 2D slice with a central-difference matrix that acts on one dimension and a smoothing matrix that acts on the other. We compare each pixel's gradient magnitude with a threshold to create a binary edge map. \textit{4 datasets:} Four 3D brain MRI scans (T1-, T2-, and PD-weighted) from the IXI dataset, stored as int16 voxels, each thresholded at its 99th-percentile voxel~\cite{henry_compilation_2021,banerjee2016edge,yang2016sparse,images2016ixi}. \textit{Correctness:} The edge map is binary, so we check it exactly against a \texttt{scipy.ndimage} Sobel reference.

\section{Experimental Results}
Each measurement was taken using a time limit of \TimeLimitSeconds{}\,s per problem, covering one warmup and at least one measurement together. We use the minimum of returned measurements. We use airspeed velocity (asv), the same framework used by NumPy~\cite{harris_array_2020}, as a benchmarking harness, allowing us to isolate each run in a separate process to guard against failures, which were frequent. We ran these experiments on a machine with 2x Intel Xeon Gold 6226 @ 2.7\,GHz (24 cores/node) CPUs, 192 GB RAM, and 2 Nvidia Tesla V100 GPUs. SAPS is not a small benchmark. Running all \NumDatasets{} datasets for \TimeLimitSeconds{}\,s each across \NumFrameworks{} frameworks took around 1000 hours of compute. For each framework we measure wall-clock time relative to the best time across all the frameworks and plot this using a performance profile. The x-axis represents the slowdown relative to the best run ($t/t_{best}$), and the y-axis is the fraction of the benchmark suite completed within that slowdown. Benchmarks have from \MinBenchmarkProblems{} to \MaxBenchmarkProblems{} datasets, so we weight every result by benchmark: a dataset counts as one over the number of datasets in its benchmark, and every benchmark counts equally in each figure and number below.


\subsection{Performance}
\begin{figure}
  \centering
  \includegraphics[width=0.9\linewidth]{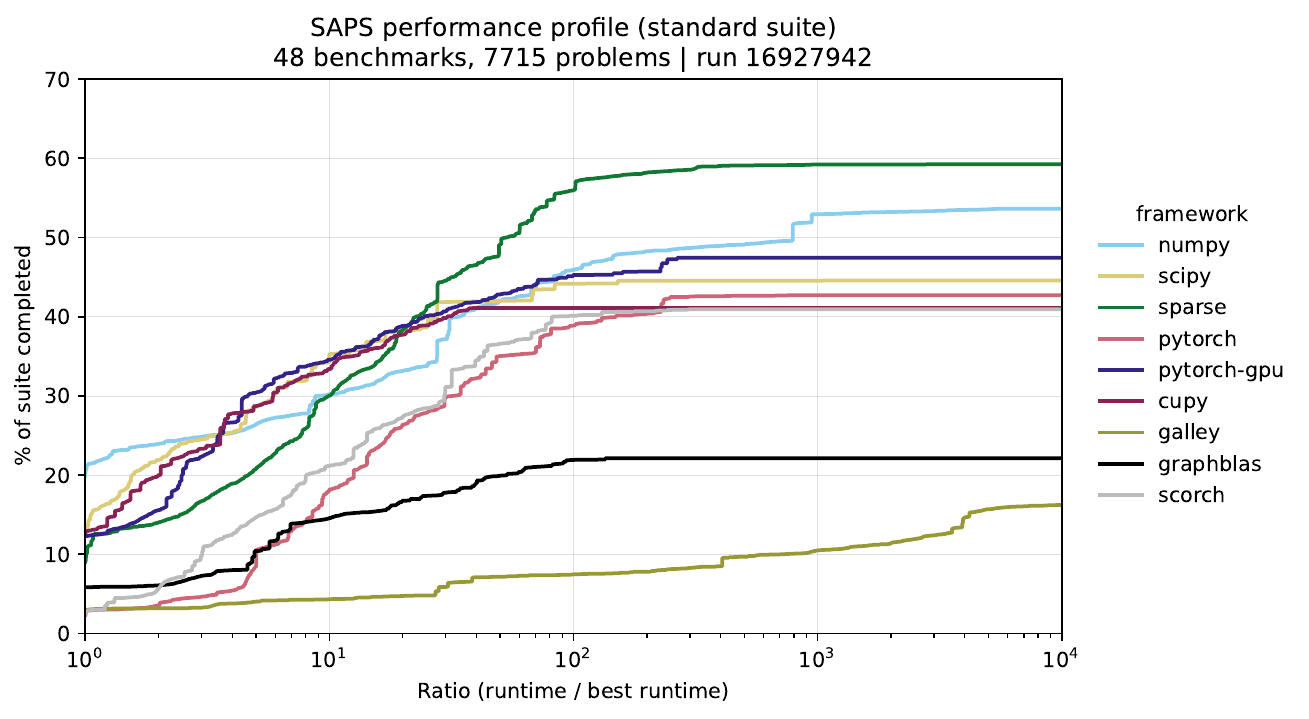}
  \caption{Performance profile on run \RunID{}, with every benchmark weighted equally.}
  \Description{Performance profile plotting, for each framework, the fraction of benchmarks completed against slowdown relative to the fastest framework.}
  \label{fig:saps-profile}
\end{figure}

Figure~\ref{fig:saps-profile} shows how fast each framework is on the problems it solves; its plateaus reflect the benchmark coverage ceiling discussed in Section~\ref{sec:failure-analysis}. NumPy is the fastest framework most often (\FastestPctNumpy\%), ahead of CuPy (\FastestPctCupy\%), SciPy (\FastestPctScipy\%), and PyTorch on the GPU (\FastestPctPytorchGpu\%). PyData/Sparse is fastest less often (\FastestPctSparse\%), but it completes the most, and it overtakes NumPy at about \CrossoverRatio$\times$. Galley rises slowly, solving only \WithinTenPctGalley\% of problems within 10$\times$ of the best, which suggests that per-program optimization carries a large constant cost. 

\begin{figure}
  \begin{minipage}[t]{0.425\linewidth}
  \centering
  \includegraphics[width=\linewidth]{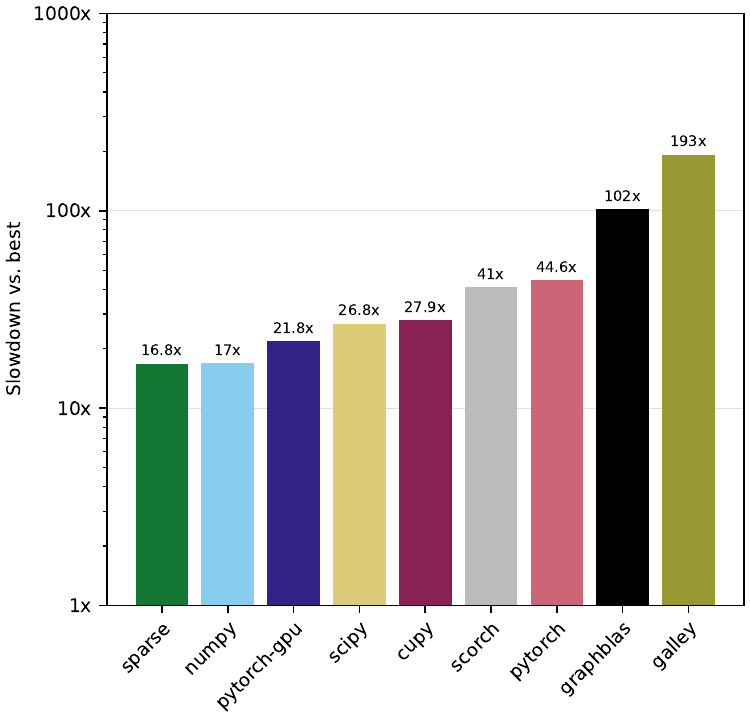}
  \caption{Penalized speed on run \RunID{}: each framework's geometric mean slowdown relative to the fastest framework, over the problems that at least one framework solved, with each of the \NumScoredBenchmarks{} benchmarks that have such a problem weighted equally. A failure counts as the \TimeLimitSeconds\,s measurement timeout, and slowdowns are capped at \MaxSlowdown$\times$. Shorter bars are better.}
  \Description{Bar chart of geometric mean slowdown on a log axis from 1x to 1000x for each framework, sorted from fastest to slowest.}
  \label{fig:penalized-speed}
  \end{minipage}\hfill
  \begin{minipage}[t]{0.5525\linewidth}
  \centering
  \includegraphics[width=\linewidth]{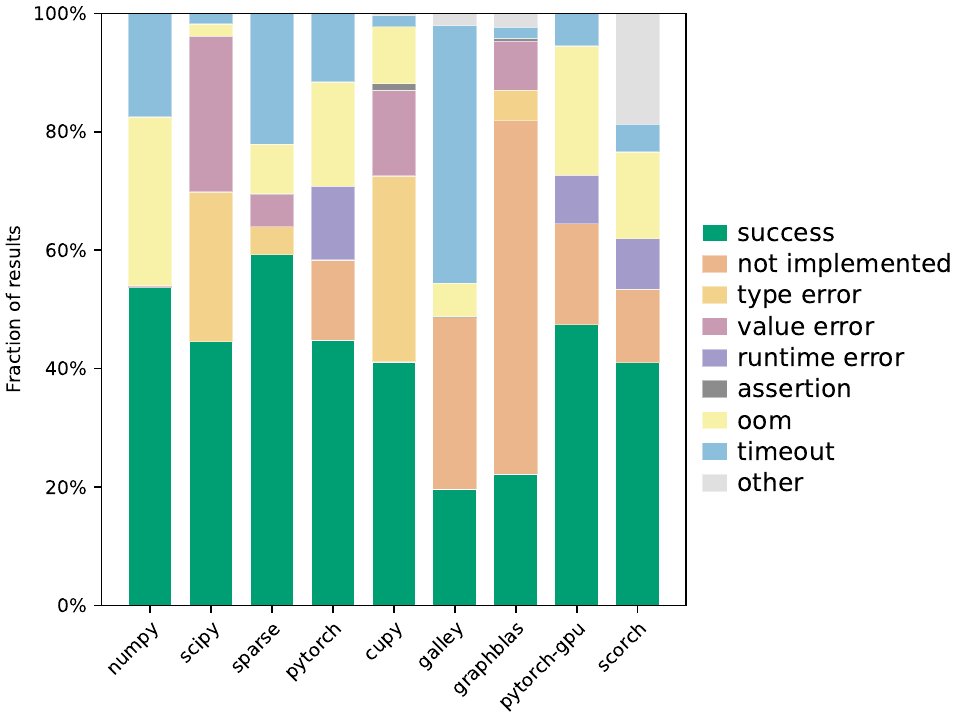}
  \caption{Outcome of every run for each framework on run \RunID{}. Successes plus each failure type, as a fraction of all runs, with every benchmark weighted equally.}
  \Description{Stacked bar chart per framework showing the fraction of runs that succeeded and the fraction ending in each failure type.}
  \label{fig:framework-outcomes}
  \end{minipage}
\end{figure}

Figure~\ref{fig:penalized-speed} combines speed and coverage into one score by charging each failure the full \TimeLimitSeconds\,s budget. Under this score, PyData/Sparse and NumPy are nearly tied for first, at \PenalizedSpeedSparse$\times$ and \PenalizedSpeedNumpy$\times$ from the best, followed by PyTorch on the GPU at \PenalizedSpeedPytorchGpu$\times$. The optimizing compiler Galley comes last at \PenalizedSpeedGalley$\times$, behind GraphBLAS at \PenalizedSpeedGraphblas$\times$, and Scorch is in the middle at \PenalizedSpeedScorch$\times$ (\ref{rq:optimization}). Moving PyTorch to the GPU halves its score (\PenalizedSpeedPytorch$\times$ to \PenalizedSpeedPytorchGpu$\times$): the GPU version is about 4$\times$ faster where both finish and finishes slightly more (\CompletionPctPytorchGpu\% versus \CompletionPctPytorch\%).

\begin{figure}
  \centering
  \includegraphics[width=\textwidth,height=0.82\textheight,keepaspectratio]{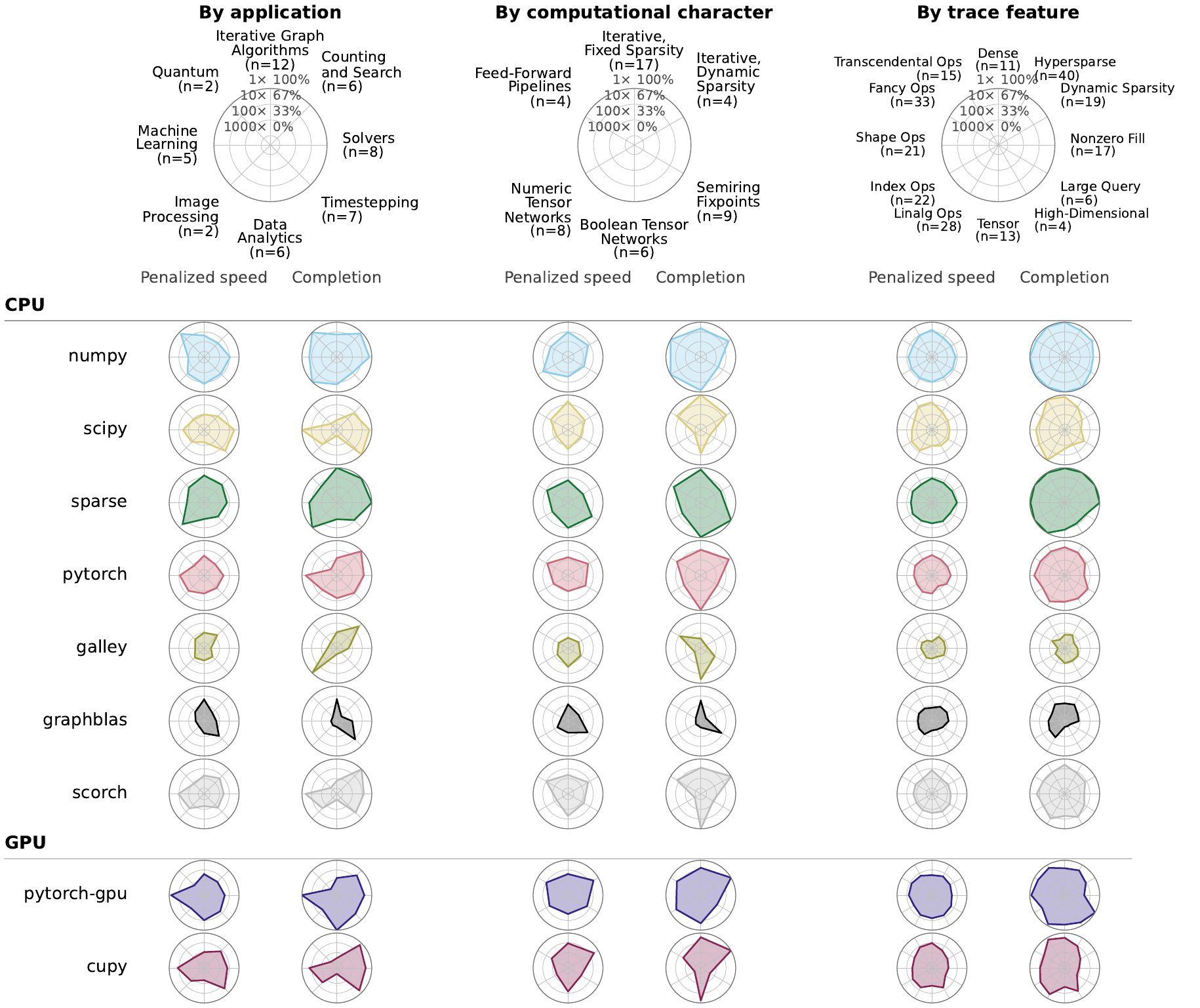}
  \caption{Per-framework radar plots on run \RunID{}, CPU frameworks first and GPU frameworks below. The left pair of columns groups problems by application, the middle pair by computational character, and the right pair by tracing-derived feature tags (\texttt{feature-*}, \autoref{tab:structure}), where a problem counts toward every feature its benchmark carries; the radar at the top of each pair names its axes, with $n$ the number of benchmarks on each axis, and marks its rings for both metrics; the small radars below keep the same axis order and rings. Every benchmark is weighted equally within each group. Penalized speed is the geometric mean slowdown relative to the fastest framework over every problem some framework solved, where a failure counts as the \TimeLimitSeconds\,s measurement timeout and slowdowns are capped at \MaxSlowdown$\times$; its rings mark 1$\times$ (outer), 10$\times$, 100$\times$, and \MaxSlowdown$\times$. Completion is the number of problems solved relative to the framework that solved the most in that group, with the outer ring at 100\%. Larger shapes are better.}
  \Description{A grid of radar plots. Three unfilled radars at the top label the axes: \NumApplicationAreas{} application groups on the left, \NumCharacters{} computational-character groups in the middle, and \NumFeatureTags{} feature tags on the right. Below, each of \NumFrameworks{} frameworks (numpy, scipy, sparse, pytorch, galley, graphblas, and scorch on CPU; pytorch-gpu and cupy on GPU) has one row of six filled radars: penalized speed and completion by application, by computational character, and by feature tag.}
  \label{fig:radar}
\end{figure}

The overall scores hide large differences between groups, which Figure~\ref{fig:radar} breaks down (\ref{rq:characteristics}). No framework is best everywhere. Specifically, SciPy is fastest on solvers, timestepping, and fixed-sparsity iterative problems; PyData/Sparse leads on graph algorithms and semiring fixpoints, with GraphBLAS second on semiring fixpoints, and is fastest on counting and Boolean tensor networks, where Scorch completes slightly more; NumPy leads on dense and tensor workloads such as quantum circuits and numeric tensor networks; and the GPU frameworks lead on machine learning and on iterative algorithms with dynamic sparsity. Even though Galley is last overall, it is the fastest framework on graph pattern counting, showing that an optimizing compiler can win on workloads that match its design.

Aggregate scores also hide how decisively a framework wins the benchmarks it is best at. Table~\ref{tab:wins} lists, for each framework, the benchmarks it wins by penalized speed and its margin over the runner-up. Every framework wins at least one benchmark. Some frameworks with poor overall scores win by wide margins: GraphBLAS wins \TopWinGraphblas{} by \TopWinMarginGraphblas$\times$, and Galley wins \TopWinGalley{} by \TopWinMarginGalley$\times$ and subgraph matching narrowly. Conversely, SciPy wins the most benchmarks (\WinsCountScipy), mostly solvers and timestepping, but by a geometric-mean margin of only \WinMarginScipy$\times$.

\begin{table}[tbp]
\footnotesize
\setlength{\tabcolsep}{4pt}
\caption{The benchmarks each framework wins on run \RunID{}, by penalized speed. Frameworks within 1.1$\times$ of the best share a win. The margin is the runner-up's penalized speed over the winner's. Each row lists its widest wins, then its ties.}
\label{tab:wins}
\begin{tabularx}{\linewidth}{@{}l r >{\raggedright\arraybackslash}X@{}}
\toprule
\textbf{Framework} & \textbf{Wins} & \textbf{Widest wins (margin over runner-up)} \\
\midrule
SciPy & 12 & AMG-Preconditioned CG (7.1$\times$ over NumPy); DAE BDF (4.3$\times$ over PyData/Sparse); Jacobi-Preconditioned CG (3.2$\times$ over CuPy); Weighted Model Counting (tied with NumPy, PyData/Sparse); and 8 more \\
NumPy & 9 & CCSD (only solver); HOSVD 3D (only solver); PageRank (57$\times$ over Galley); Floyd-Warshall (tied with PyTorch, Scorch, PyData/Sparse); Weighted Model Counting (tied with SciPy, PyData/Sparse); and 4 more \\
PyData/Sparse & 8 & MRI Sobel Edge Detection (30$\times$ over NumPy); Transitive Reduction (19$\times$ over PyTorch GPU); FastSV (16$\times$ over NumPy); Floyd-Warshall (tied with NumPy, PyTorch, Scorch); Triangle Counting (tied with Galley); Weighted Model Counting (tied with NumPy, SciPy); and 2 more \\
PyTorch GPU & 7 & CP-ALS 5D (only solver); CP-ALS 4D (38$\times$ over PyTorch); MSSP (9.0$\times$ over PyTorch); GCN Backward (tied with CuPy); and 3 more \\
CuPy & 6 & Finite Difference 2D (3.5$\times$ over PyTorch GPU); Finite Difference 1D (2.4$\times$ over PyTorch GPU); Model Counting (2.3$\times$ over Scorch); GCN Backward (tied with PyTorch GPU); and 2 more \\
Galley & 3 & 4-Clique Counting (14$\times$ over PyData/Sparse); Subgraph Matching (1.12$\times$ over PyData/Sparse); Triangle Counting (tied with PyData/Sparse) \\
GraphBLAS & 3 & MS-BFS (42$\times$ over PyData/Sparse); Transitive Closure (8.1$\times$ over PyData/Sparse); Betweenness Centrality (5.0$\times$ over PyData/Sparse) \\
PyTorch & 2 & MRI Masked Edge Detection (1.9$\times$ over Scorch); Floyd-Warshall (tied with NumPy, Scorch, PyData/Sparse) \\
Scorch & 2 & LTH Conv-2 (4.4$\times$ over PyTorch GPU); Floyd-Warshall (tied with NumPy, PyTorch, PyData/Sparse) \\
\bottomrule
\end{tabularx}
\end{table}

\subsection{Stressing Specific Optimizations}
\begin{enumerate}
    \item \textbf{Tensor Contraction Ordering.}
    The tensor network problems were challenging for most frameworks to handle because they stressed high-level program optimization. To handle these problems, the framework needs to break down the einsum into a sequence of binary or ternary operations which minimize the size of intermediate results. All frameworks struggled with this and many lacked an interface to even enable it.
    \item \textbf{Operator Fusion/Materialization.}
    Many of the iterative kernels chain together SpMVs, vector updates, and residual checks, which gives frameworks an opportunity to fuse these steps or materialize intermediates as concrete arrays. The ability to keep temporary work cheap by fusing steps and avoiding unnecessary materialization, without altering any of the Array-API code, is a key feature we are testing for in these frameworks. Scorch can sometimes fuse operations (such as elementwise operations into matrix multiplications), and Galley can fuse complex einsums into efficient sequences of operations. However, Galley cannot automatically fuse across call boundaries, and Scorch's fusion capabilities are limited to specific patterns.
    \item \textbf{Format Selection/Sparsity Preservation.}
    Sparse workload efficiency is heavily dependent on whether intermediates remain sparse during computation. SpGEMM can often lower sparsity and raise fill-in, while sparse-dense multiplication or preconditioning can frequently lead to dense outputs. Format selection relies on picking a sparse format that matches the sparsity patterns it contains. Ensuring that the format is appropriate for the task, and maintaining it through temporary results, is a key ability we are testing in this suite. The best performing frameworks should avoid converting sparse intermediates to dense unless truly necessary, and should isolate unavoidable dense work from the sparse computation. Galley wins \TopWinGalley{} by \TopWinMarginGalley$\times$ and subgraph matching narrowly, graph pattern-counting queries where estimating memory blowups before they occur is crucial.
    \item \textbf{Fill-Value Handling.}
    PyData/Sparse supports nonzero fill values natively, and NumPy, which stores every array densely, handles them by construction, although it runs out of memory on many of these problems. Most other frameworks reject nonzero fill values outright: SciPy and CuPy raise \texttt{TypeError} or \texttt{ValueError}, and PyTorch, Scorch, and GraphBLAS report the operations as not implemented.
\end{enumerate}

\subsection{Failure Analysis}\label{sec:failure-analysis}
Each failed run gets one category. Runs that exceed the \TimeLimitSeconds\,s measurement budget or are killed by the process limit count as timeouts, other failures take the first known error found in the ASV log (out of memory, \texttt{NotImplementedError}, \texttt{TypeError}, \ldots), and failures with no recognizable error, including runs that exited after printing only SAPS's own progress messages, count as other. 

Figure~\ref{fig:framework-outcomes} shows that no framework covers the suite (\ref{rq:completeness}): PyData/Sparse completes \CompletionPctSparse\% of the suite, NumPy \CompletionPctNumpy\%, and the others \CompletionOthersLow--\CompletionOthersHigh\%. More than half (\ErrorFailurePct\%) of the failures are errors from missing features rather than time or memory limits. For instance, GraphBLAS lacks Array API functions, PyTorch and Scorch lack sparse broadcasting and kernels, and SciPy and CuPy reject broadcasting, more than two dimensions, and nonzero fill values. NumPy instead mostly runs out of memory, as PyTorch most often does, and Galley mostly times out. These gaps set the plateaus in Figure~\ref{fig:saps-profile}: NumPy is fastest most often (\FastestPctNumpy\%), but it levels off at \CompletionPctNumpy\% completion, below PyData/Sparse's \CompletionPctSparse\%.




\section{Conclusions}
To make an analogy to the history of database development, sparse computing is still in the era of hierarchical and network data models. Only once effective optimizers such as System R~\cite{astrahan_system_1976} were developed was the field of databases able to converge on a unified data-independent relational interface like SQL~\cite{stonebraker_what_2024}. In publishing this benchmark, we hope to inspire the array programming language community towards building more robust optimizers and more complete systems, and to develop languages that make numerical programming more productive and enjoyable for humans.

\section{Data Availability Statement}
The benchmarks are open source on GitHub~\cite{saps_github_2026}, each release is archived on Zenodo~\cite{ahrens_sparsearrayprogrammingsuitesparsearrayprogrammingsuite_2026}, and all datasets used are freely available. The suite's website documents every benchmark, generator, and dataset, and results~\cite{saps_website_2026}. The generated inputs of cacheable generators are mirrored to Zenodo~\cite{saps_zenodo_2026}, with the license of each generator recorded. We intend to submit an artifact for review.

\section{Acknowledgments}

This work was supported by NSF POSE Award 2612044.

\bibliographystyle{ACM-Reference-Format}
\bibliography{references,references_generated}

@software{ahrens_sparsearrayprogrammingsuitesparsearrayprogrammingsuite_2026,
	title = {{SparseArrayProgrammingSuite}/{SparseArrayProgrammingSuite}: {Release} v0.4.0},
	shorttitle = {{SparseArrayProgrammingSuite}/{SparseArrayProgrammingSuite}},
	url = {https://zenodo.org/records/25434802},
	doi = {10.5281/zenodo.25434802},
	urldate = {2026-12-20},
	publisher = {Zenodo},
	author = {Ahrens, Willow and Berol, Benjamin and Deeds, Kyle and Gokarakonda, Vilohith and Duddu, Akarsh and Chen, Taishan and Aadharsh-Rajkumar and Baek, Jaehun and tarundevi and Wan, Richard and Xu, Jeffrey and halliprateek and Ilisha and Wang, Grace and Joglekar, Aarav and Reddygari, Rithvik and Wang, Kevin and Sahni, Kabir and Suleimanova, Kseniia and Sreekanth, Vickrant and Sum, Pau and ramyapolaki},
	month = dec,
	year = {2026},
}

@article{li_qasmbench_2023,
author = {Li, Ang and Stein, Samuel and Krishnamoorthy, Sriram and Ang, James},
title = {QASMBench: A Low-Level Quantum Benchmark Suite for NISQ Evaluation and Simulation},
year = {2023},
issue_date = {June 2023},
publisher = {Association for Computing Machinery},
address = {New York, NY, USA},
volume = {4},
number = {2},
url = {https://doi.org/10.1145/3550488},
doi = {10.1145/3550488},
journal = {ACM Transactions on Quantum Computing},
month = feb,
articleno = {10},
numpages = {26}
}

@inproceedings{catalyurek_fine-grain_2001,
	title = {A fine-grain hypergraph model for {2D} decomposition of sparse matrices},
	issn = {1530-2075},
	doi = {10.1109/IPDPS.2001.925093},
	booktitle = {Proceedings 15th {International} {Parallel} and {Distributed} {Processing} {Symposium}. {IPDPS} 2001},
	author = {Catalyurek, U.V.},
	month = apr,
	year = {2001},
	pages = {1199--1204},
}

@book{noauthor_ieee_2018,
	address = {New York, NY},
	title = {{IEEE} 754-2018 {Standard} for {Floating}-{Point} {Arithmetic}},
	isbn = {978-0-7381-5752-8 978-0-7381-5753-5},
	url = {http://754r.ucbtest.org/drafts/P754-238.pdf},
	language = {en},
	urldate = {2018-06-21},
	publisher = {Institute of Electrical and Electronics Engineers},
	year = {2018},
	note = {OCLC: 259731234},
}

@inproceedings{yan_csrrv_2022,
	address = {Berlin, Heidelberg},
	title = {{CSR}\&{RV}: {An} {Efficient} {Value} {Compression} {Format} for {Sparse} {Matrix}-{Vector} {Multiplication}},
	isbn = {978-3-031-21394-6},
	shorttitle = {{CSR}\&{RV}},
	url = {https://doi.org/10.1007/978-3-031-21395-3_5},
	doi = {10.1007/978-3-031-21395-3_5},
	urldate = {2025-02-12},
	booktitle = {Network and {Parallel} {Computing}: 19th {IFIP} {WG} 10.3 {International} {Conference}, {NPC} 2022, {Jinan}, {China}, {September} 24–25, 2022, {Proceedings}},
	publisher = {Springer-Verlag},
	author = {Yan, Junjun and Chen, Xinhai and Liu, Jie},
	month = sep,
	year = {2022},
	pages = {54--60},
}

@article{karypis_fast_1998,
	title = {A {Fast} and {High} {Quality} {Multilevel} {Scheme} for {Partitioning} {Irregular} {Graphs}},
	volume = {20},
	issn = {1064-8275},
	url = {https://epubs.siam.org/doi/10.1137/S1064827595287997},
	doi = {10.1137/S1064827595287997},
	number = {1},
	urldate = {2019-11-05},
	journal = {SIAM Journal on Scientific Computing},
	author = {Karypis, George. and Kumar, Vipin.},
	month = jan,
	year = {1998},
	pages = {359--392},
}

@inproceedings{chen_corder_2021,
	address = {New York, NY, USA},
	series = {{PPoPP} '21},
	title = {Corder: cache-aware reordering for optimizing graph analytics},
	isbn = {978-1-4503-8294-6},
	shorttitle = {Corder},
	url = {https://doi.org/10.1145/3437801.3441606},
	doi = {10.1145/3437801.3441606},
	urldate = {2021-06-19},
	booktitle = {Proceedings of the 26th {ACM} {SIGPLAN} {Symposium} on {Principles} and {Practice} of {Parallel} {Programming}},
	publisher = {Association for Computing Machinery},
	author = {Chen, YuAng and Chung, Yeh-Ching},
	month = feb,
	year = {2021},
	pages = {472--473},
}

@article{abubaker_spatiotemporal_2019,
	title = {Spatiotemporal {Graph} and {Hypergraph} {Partitioning} {Models} for {Sparse} {Matrix}-{Vector} {Multiplication} on {Many}-{Core} {Architectures}},
	volume = {30},
	issn = {1558-2183},
	doi = {10.1109/TPDS.2018.2864729},
	number = {2},
	journal = {IEEE Transactions on Parallel and Distributed Systems},
	author = {Abubaker, Nabil and Akbudak, Kadir and Aykanat, Cevdet},
	month = feb,
	year = {2019},
	note = {Conference Name: IEEE Transactions on Parallel and Distributed Systems},
	pages = {445--458},
}

@article{ferragina_improving_2022,
	title = {Improving matrix-vector multiplication via lossless grammar-compressed matrices},
	volume = {15},
	issn = {2150-8097},
	url = {https://doi.org/10.14778/3547305.3547321},
	doi = {10.14778/3547305.3547321},
	number = {10},
	urldate = {2025-01-15},
	journal = {Proc. VLDB Endow.},
	author = {Ferragina, Paolo and Manzini, Giovanni and Gagie, Travis and Köppl, Dominik and Navarro, Gonzalo and Striani, Manuel and Tosoni, Francesco},
	month = jun,
	year = {2022},
	pages = {2175--2187},
}

@inproceedings{li_efficient_2019,
	address = {New York, NY, USA},
	series = {{ICS} '19},
	title = {Efficient and {Effective} {Sparse} {Tensor} {Reordering}},
	isbn = {978-1-4503-6079-1},
	url = {http://doi.acm.org/10.1145/3330345.3330366},
	doi = {10.1145/3330345.3330366},
	urldate = {2019-11-12},
	booktitle = {Proceedings of the {ACM} {International} {Conference} on {Supercomputing}},
	publisher = {ACM},
	author = {Li, Jiajia and Uçar, Bora and Çatalyürek, Ümit V. and Sun, Jimeng and Barker, Kevin and Vuduc, Richard},
	year = {2019},
	pages = {227--237},
}

@inproceedings{vuduc_fast_2005,
	address = {Berlin, Heidelberg},
	series = {Lecture {Notes} in {Computer} {Science}},
	title = {Fast {Sparse} {Matrix}-{Vector} {Multiplication} by {Exploiting} {Variable} {Block} {Structure}},
	isbn = {978-3-540-32079-1},
	doi = {10.1007/11557654_91},
	language = {en},
	booktitle = {High {Performance} {Computing} and {Communications}},
	publisher = {Springer},
	author = {Vuduc, Richard W. and Moon, Hyun-Jin},
	editor = {Yang, Laurence T. and Rana, Omer F. and Di Martino, Beniamino and Dongarra, Jack},
	year = {2005},
	pages = {807--816},
}

@inproceedings{ahrens_fill_2018,
	series = {{IPDPS}},
	title = {A {Fill} {Estimation} {Algorithm} for {Sparse} {Matrices} and {Tensors} in {Blocked} {Formats}},
	copyright = {All rights reserved},
	url = {https://doi.org/10.1109/IPDPS.2018.00064},
	doi = {10.1109/IPDPS.2018.00064},
	booktitle = {2018 {IEEE} {International} {Parallel} and {Distributed} {Processing} {Symposium} ({IPDPS})},
	publisher = {IPDPS},
	author = {Ahrens, Willow and Xu, Helen and Schiefer, Nicholas},
	month = may,
	year = {2018},
	pages = {546--556},
}

@article{coulter_acms_1997,
	title = {{ACM}'{S} computing classification system reflects changing times},
	volume = {40},
	issn = {0001-0782},
	url = {https://dl.acm.org/doi/10.1145/265563.265579},
	doi = {10.1145/265563.265579},
	number = {12},
	urldate = {2026-11-12},
	journal = {Communications of the ACM},
	author = {Coulter, Neal},
	month = dec,
	year = {1997},
	pages = {111--112},
}

@misc{noauthor_python_nodate,
	author = {{Python Software Foundation}},
	title = {Python {Software} {Foundation} {Code} of {Conduct} - {Python} {Software} {Foundation} {Policies}},
	url = {https://policies.python.org/python.org/code-of-conduct/},
	urldate = {2026-11-12},
	year = {2026},
}

@article{wilkinson_fair_2016,
	title = {The {FAIR} {Guiding} {Principles} for scientific data management and stewardship},
	volume = {3},
	copyright = {2016 The Author(s)},
	issn = {2052-4463},
	url = {https://www.nature.com/articles/sdata201618},
	doi = {10.1038/sdata.2016.18},
	language = {en},
	number = {1},
	urldate = {2026-11-11},
	journal = {Scientific Data},
	publisher = {Nature Publishing Group},
	author = {Wilkinson, Mark D. and Dumontier, Michel and Aalbersberg, IJsbrand Jan and Appleton, Gabrielle and Axton, Myles and Baak, Arie and Blomberg, Niklas and Boiten, Jan-Willem and da Silva Santos, Luiz Bonino and Bourne, Philip E. and Bouwman, Jildau and Brookes, Anthony J. and Clark, Tim and Crosas, Mercè and Dillo, Ingrid and Dumon, Olivier and Edmunds, Scott and Evelo, Chris T. and Finkers, Richard and Gonzalez-Beltran, Alejandra and Gray, Alasdair J. G. and Groth, Paul and Goble, Carole and Grethe, Jeffrey S. and Heringa, Jaap and ’t Hoen, Peter A. C. and Hooft, Rob and Kuhn, Tobias and Kok, Ruben and Kok, Joost and Lusher, Scott J. and Martone, Maryann E. and Mons, Albert and Packer, Abel L. and Persson, Bengt and Rocca-Serra, Philippe and Roos, Marco and van Schaik, Rene and Sansone, Susanna-Assunta and Schultes, Erik and Sengstag, Thierry and Slater, Ted and Strawn, George and Swertz, Morris A. and Thompson, Mark and van der Lei, Johan and van Mulligen, Erik and Velterop, Jan and Waagmeester, Andra and Wittenburg, Peter and Wolstencroft, Katherine and Zhao, Jun and Mons, Barend},
	month = mar,
	year = {2016},
	pages = {160018},
}

@article{harris_array_2020,
	title = {Array programming with {NumPy}},
	volume = {585},
	copyright = {2020 The Author(s)},
	issn = {1476-4687},
	url = {https://www.nature.com/articles/s41586-020-2649-2},
	doi = {10.1038/s41586-020-2649-2},
	language = {en},
	number = {7825},
	urldate = {2020-10-05},
	journal = {Nature},
	publisher = {Nature Publishing Group},
	author = {Harris, Charles R. and Millman, K. Jarrod and van der Walt, Stéfan J. and Gommers, Ralf and Virtanen, Pauli and Cournapeau, David and Wieser, Eric and Taylor, Julian and Berg, Sebastian and Smith, Nathaniel J. and Kern, Robert and Picus, Matti and Hoyer, Stephan and van Kerkwijk, Marten H. and Brett, Matthew and Haldane, Allan and del Río, Jaime Fernández and Wiebe, Mark and Peterson, Pearu and Gérard-Marchant, Pierre and Sheppard, Kevin and Reddy, Tyler and Weckesser, Warren and Abbasi, Hameer and Gohlke, Christoph and Oliphant, Travis E.},
	month = sep,
	year = {2020},
	note = {Number: 7825},
	pages = {357--362},
}

@inproceedings{okuta_cupy_nodate,
	title = {{CuPy}: {A} {NumPy}-{Compatible} {Library} for {NVIDIA} {GPU} {Calculations}},
	booktitle = {Proceedings of Workshop on Machine Learning Systems (LearningSys) in The Thirty-first Annual Conference on Neural Information Processing Systems (NIPS)},
	year = {2017},
	language = {en},
	author = {Okuta, Ryosuke and Unno, Yuya and Nishino, Daisuke and Hido, Shohei and Loomis, Crissman},
}

@inproceedings{dabic_sampling_2021,
	title = {Sampling {Projects} in {GitHub} for {MSR} {Studies}},
	issn = {2574-3864},
	url = {https://ieeexplore.ieee.org/document/9463094},
	doi = {10.1109/MSR52588.2021.00074},
	urldate = {2026-11-11},
	booktitle = {2021 {IEEE}/{ACM} 18th {International} {Conference} on {Mining} {Software} {Repositories} ({MSR})},
	author = {Dabic, Ozren and Aghajani, Emad and Bavota, Gabriele},
	month = may,
	year = {2021},
	note = {ISSN: 2574-3864},
	pages = {560--564},
}

@inproceedings{ansel_pytorch_2024,
	address = {New York, NY, USA},
	series = {{ASPLOS} '24},
	title = {{PyTorch} 2: {Faster} {Machine} {Learning} {Through} {Dynamic} {Python} {Bytecode} {Transformation} and {Graph} {Compilation}},
	volume = {2},
	isbn = {979-8-4007-0385-0},
	shorttitle = {{PyTorch} 2},
	url = {https://dl.acm.org/doi/10.1145/3620665.3640366},
	doi = {10.1145/3620665.3640366},
	urldate = {2026-01-12},
	booktitle = {Proceedings of the 29th {ACM} {International} {Conference} on {Architectural} {Support} for {Programming} {Languages} and {Operating} {Systems}, {Volume} 2},
	publisher = {Association for Computing Machinery},
	author = {Ansel, Jason and Yang, Edward and He, Horace and Gimelshein, Natalia and Jain, Animesh and Voznesensky, Michael and Bao, Bin and Bell, Peter and Berard, David and Burovski, Evgeni and Chauhan, Geeta and Chourdia, Anjali and Constable, Will and Desmaison, Alban and DeVito, Zachary and Ellison, Elias and Feng, Will and Gong, Jiong and Gschwind, Michael and Hirsh, Brian and Huang, Sherlock and Kalambarkar, Kshiteej and Kirsch, Laurent and Lazos, Michael and Lezcano, Mario and Liang, Yanbo and Liang, Jason and Lu, Yinghai and Luk, C. K. and Maher, Bert and Pan, Yunjie and Puhrsch, Christian and Reso, Matthias and Saroufim, Mark and Siraichi, Marcos Yukio and Suk, Helen and Zhang, Shunting and Suo, Michael and Tillet, Phil and Zhao, Xu and Wang, Eikan and Zhou, Keren and Zou, Richard and Wang, Xiaodong and Mathews, Ajit and Wen, William and Chanan, Gregory and Wu, Peng and Chintala, Soumith},
	month = apr,
	year = {2024},
	pages = {929--947},
}

@article{astrahan_system_1976,
	title = {System {R}: relational approach to database management},
	volume = {1},
	issn = {0362-5915},
	shorttitle = {System {R}},
	url = {https://dl.acm.org/doi/10.1145/320455.320457},
	doi = {10.1145/320455.320457},
	number = {2},
	urldate = {2026-11-13},
	journal = {ACM Transactions on Database Systems (TODS)},
	author = {Astrahan, M. M. and Blasgen, M. W. and Chamberlin, D. D. and Eswaran, K. P. and Gray, J. N. and Griffiths, P. P. and King, W. F. and Lorie, R. A. and McJones, P. R. and Mehl, J. W. and Putzolu, G. R. and Traiger, I. L. and Wade, B. W. and Watson, V.},
	month = jun,
	year = {1976},
	pages = {97--137},
}

@article{stonebraker_what_2024,
	title = {What {Goes} {Around} {Comes} {Around}... {And} {Around}...},
	volume = {53},
	issn = {0163-5808},
	url = {https://dl.acm.org/doi/10.1145/3685980.3685984},
	doi = {10.1145/3685980.3685984},
	number = {2},
	urldate = {2026-11-13},
	journal = {ACM SIGMOD Record},
	author = {Stonebraker, Michael and Pavlo, Andrew},
	month = jul,
	year = {2024},
	pages = {21--37},
}

@book{moore_shortest_1959,
	series = {Bell {Telephone} {System}. {Technical} publications. monograph},
	title = {The {Shortest} {Path} {Through} a {Maze}},
	url = {https://books.google.com/books?id=IVZBHAAACAAJ},
	publisher = {Bell Telephone System.},
	author = {Moore, E.F.},
	year = {1959},
}

@article{lasby_dynamic_2024,
	title = {Dynamic {Sparse} {Training} with {Structured} {Sparsity}},
	volume = {2024},
	url = {https://proceedings.iclr.cc/paper_files/paper/2024/hash/8c5f30296296d2ae402ebbd09aaa9c12-Abstract-Conference.html},
	language = {en},
	urldate = {2026-11-13},
	journal = {International Conference on Learning Representations},
	author = {Lasby, Mike and Golubeva, Anna and Evci, Utku and Nica, Mihai and Ioannou, Yani},
	month = may,
	year = {2024},
	pages = {32982--33010},
}

@inproceedings{donenfeld_unified_2022,
	title = {Unified {Compilation} for {Lossless} {Compression} and {Sparse} {Computing}},
	doi = {10.1109/CGO53902.2022.9741282},
	booktitle = {2022 {IEEE}/{ACM} {International} {Symposium} on {Code} {Generation} and {Optimization} ({CGO})},
	author = {Donenfeld, Daniel and Chou, Stephen and Amarasinghe, Saman},
	month = apr,
	year = {2022},
	pages = {205--216},
}

@inproceedings{ragan-kelley_halide_2013,
	address = {New York, NY, USA},
	series = {{PLDI} '13},
	title = {Halide: a language and compiler for optimizing parallelism, locality, and recomputation in image processing pipelines},
	isbn = {978-1-4503-2014-6},
	shorttitle = {Halide},
	url = {http://doi.org/10.1145/2491956.2462176},
	doi = {10.1145/2491956.2462176},
	urldate = {2021-09-10},
	booktitle = {Proceedings of the 34th {ACM} {SIGPLAN} {Conference} on {Programming} {Language} {Design} and {Implementation}},
	publisher = {Association for Computing Machinery},
	author = {Ragan-Kelley, Jonathan and Barnes, Connelly and Adams, Andrew and Paris, Sylvain and Durand, Frédo and Amarasinghe, Saman},
	month = jun,
	year = {2013},
	pages = {519--530},
}

@article{lemire_roaring_2018,
	title = {Roaring bitmaps: {Implementation} of an optimized software library: {Roaring} bitmaps: {Implementation} of an optimized software library},
	volume = {48},
	issn = {00380644},
	shorttitle = {Roaring bitmaps},
	url = {https://onlinelibrary.wiley.com/doi/10.1002/spe.2560},
	doi = {10.1002/spe.2560},
	language = {en},
	number = {4},
	urldate = {2023-04-13},
	journal = {Software: Practice and Experience},
	author = {Lemire, Daniel and Kaser, Owen and Kurz, Nathan and Deri, Luca and O'Hara, Chris and Saint-Jacques, François and Ssi-Yan-Kai, Gregory},
	month = apr,
	year = {2018},
	pages = {867--895},
}

@incollection{biere_chapter_2021,
	series = {Frontiers in {Artificial} {Intelligence} and {Applications}},
	title = {Chapter 25. {Model} {Counting}},
	isbn = {978-1-64368-160-3 978-1-64368-161-0},
	url = {http://ebooks.iospress.nl/doi/10.3233/FAIA201009},
	doi = {10.3233/FAIA201009},
	language = {en},
	urldate = {2026-11-13},
	booktitle = {Handbook of {Satisfiability}},
	publisher = {IOS Press},
	author = {Gomes, Carla P. and Sabharwal, Ashish and Selman, Bart},
	editor = {Biere, Armin and Heule, Marijn and Van Maaren, Hans and Walsh, Toby},
	month = feb,
	year = {2021},
}

@article{itensor,
	title={{The ITensor Software Library for Tensor Network Calculations}},
	author={Matthew Fishman and Steven R. White and E. Miles Stoudenmire},
	journal={SciPost Phys. Codebases},
	pages={4},
	year={2022},
	publisher={SciPost},
	doi={10.21468/SciPostPhysCodeb.4},
	url={https://scipost.org/10.21468/SciPostPhysCodeb.4}
}

@article{gray_hyperoptimized_2024,
	title = {Hyperoptimized {Approximate} {Contraction} of {Tensor} {Networks} with {Arbitrary} {Geometry}},
	volume = {14},
	url = {https://link.aps.org/doi/10.1103/PhysRevX.14.011009},
	doi = {10.1103/PhysRevX.14.011009},
	number = {1},
	urldate = {2026-11-13},
	journal = {Physical Review X},
	publisher = {American Physical Society},
	author = {Gray, Johnnie and Chan, Garnet Kin-Lic},
	month = jan,
	year = {2024},
	pages = {011009},
}

@inproceedings{staudt_improved_2024,
	address = {Dagstuhl, Germany},
	series = {Leibniz {International} {Proceedings} in {Informatics} ({LIPIcs})},
	title = {Improved {Cut} {Strategy} for {Tensor} {Network} {Contraction} {Orders}},
	volume = {301},
	isbn = {978-3-95977-325-6},
	issn = {1868-8969},
	url = {https://drops.dagstuhl.de/entities/document/10.4230/LIPIcs.SEA.2024.27},
	doi = {10.4230/LIPIcs.SEA.2024.27},
	urldate = {2026-11-13},
	booktitle = {22nd {International} {Symposium} on {Experimental} {Algorithms} ({SEA} 2024)},
	publisher = {Schloss Dagstuhl – Leibniz-Zentrum für Informatik},
	author = {Staudt, Christoph and Blacher, Mark and Klaus, Julien and Lippmann, Farin and Giesen, Joachim},
	editor = {Liberti, Leo},
	year = {2024},
	pages = {27:1--27:19},
}

@article{valiev_nwchem_2010,
	title = {{NWChem}: {A} comprehensive and scalable open-source solution for large scale molecular simulations},
	volume = {181},
	issn = {0010-4655},
	shorttitle = {{NWChem}},
	url = {https://www.sciencedirect.com/science/article/pii/S0010465510001438},
	doi = {10.1016/j.cpc.2010.04.018},
	number = {9},
	urldate = {2024-05-26},
	journal = {Computer Physics Communications},
	author = {Valiev, M. and Bylaska, E. J. and Govind, N. and Kowalski, K. and Straatsma, T. P. and Van Dam, H. J. J. and Wang, D. and Nieplocha, J. and Apra, E. and Windus, T. L. and de Jong, W. A.},
	month = sep,
	year = {2010},
	pages = {1477--1489},
}

@article{schindler_algorithms_2020,
	title = {Algorithms for tensor network contraction ordering},
	volume = {1},
	issn = {2632-2153},
	url = {https://doi.org/10.1088/2632-2153/ab94c5},
	doi = {10.1088/2632-2153/ab94c5},
	language = {en},
	number = {3},
	urldate = {2021-11-17},
	journal = {Machine Learning: Science and Technology},
	publisher = {IOP Publishing},
	author = {Schindler, Frank and Jermyn, Adam S.},
	month = jul,
	year = {2020},
	pages = {035001},
}

@inproceedings{solomonik_cyclops_2013,
	address = {USA},
	series = {{IPDPS} '13},
	title = {Cyclops {Tensor} {Framework}: {Reducing} {Communication} and {Eliminating} {Load} {Imbalance} in {Massively} {Parallel} {Contractions}},
	isbn = {978-0-7695-4971-2},
	shorttitle = {Cyclops {Tensor} {Framework}},
	url = {https://doi.org/10.1109/IPDPS.2013.112},
	doi = {10.1109/IPDPS.2013.112},
	urldate = {2026-02-03},
	booktitle = {Proceedings of the 2013 {IEEE} 27th {International} {Symposium} on {Parallel} and {Distributed} {Processing}},
	publisher = {IEEE Computer Society},
	author = {Solomonik, Edgar and Matthews, Devin and Hammond, Jeff and Demmel, James},
	month = may,
	year = {2013},
	pages = {813--824},
}

@inproceedings{yang_implementing_2018,
	address = {New York, NY, USA},
	series = {{ICPP} '18},
	title = {Implementing {Push}-{Pull} {Efficiently} in {GraphBLAS}},
	isbn = {978-1-4503-6510-9},
	url = {https://dl.acm.org/doi/10.1145/3225058.3225122},
	doi = {10.1145/3225058.3225122},
	urldate = {2024-03-07},
	booktitle = {Proceedings of the 47th {International} {Conference} on {Parallel} {Processing}},
	publisher = {Association for Computing Machinery},
	author = {Yang, Carl and Buluç, Aydın and Owens, John D.},
	month = aug,
	year = {2018},
	pages = {1--11},
}

@article{higham_new_2019,
	title = {A {New} {Approach} to {Probabilistic} {Rounding} {Error} {Analysis}},
	volume = {41},
	url = {https://doi.org/10.1137/18M1226312},
	doi = {10.1137/18M1226312},
	number = {5},
	journal = {SIAM Journal on Scientific Computing},
	author = {Higham, Nicholas J. and Mary, Theo},
	year = {2019},
	pages = {A2815--A2835},
}

@article{azad_hipmcl_2018,
	title = {{HipMCL}: a high-performance parallel implementation of the {Markov} clustering algorithm for large-scale networks},
	volume = {46},
	issn = {0305-1048},
	url = {https://doi.org/10.1093/nar/gkx1313},
	doi = {10.1093/nar/gkx1313},
	number = {6},
	journal = {Nucleic Acids Research},
	author = {Azad, Ariful and Pavlopoulos, Georgios A and Ouzounis, Christos A and Kyrpides, Nikos C and Buluç, Aydin},
	month = apr,
	year = {2018},
	pages = {e33--e33},
}

@article{davis_algorithm_2019,
	title = {Algorithm 1000: {SuiteSparse}:{GraphBLAS}: {Graph} {Algorithms} in the {Language} of {Sparse} {Linear} {Algebra}},
	volume = {45},
	issn = {0098-3500},
	shorttitle = {Algorithm 1000},
	url = {https://doi.org/10.1145/3322125},
	doi = {10.1145/3322125},
	number = {4},
	urldate = {2022-09-01},
	journal = {ACM Transactions on Mathematical Software},
	author = {Davis, Timothy A.},
	month = dec,
	year = {2019},
	pages = {44:1--44:25},
}

@inproceedings{yan_fast_2026,
	title = {Fast {Autoscheduling} for {Sparse} {ML} {Frameworks}},
	url = {https://ieeexplore.ieee.org/document/11394842},
	doi = {10.1109/CGO68049.2026.11394842},
	urldate = {2026-10-28},
	booktitle = {2026 {IEEE}/{ACM} {International} {Symposium} on {Code} {Generation} and {Optimization} ({CGO})},
	author = {Yan, Bobby and Root, Alexander J and Gale, Trevor and Broman, David and Kjolstad, Fredrik},
	month = jan,
	year = {2026},
	pages = {28--43},
}

@article{abbasi_sparse_2018,
	title = {Sparse: {A} more modern sparse array library},
	shorttitle = {Sparse},
	url = {https://proceedings.scipy.org/articles/Majora-4af1f417-00a},
	doi = {10.25080/Majora-4af1f417-00a},
	language = {en},
	urldate = {2025-04-30},
	journal = {scipy},
	author = {Abbasi, Hameer},
	month = jun,
	year = {2018},
}

@article{virtanen_scipy_2020,
	title = {{SciPy} 1.0: fundamental algorithms for scientific computing in {Python}},
	volume = {17},
	copyright = {2020 The Author(s)},
	issn = {1548-7105},
	shorttitle = {{SciPy} 1.0},
	url = {https://www.nature.com/articles/s41592-019-0686-2},
	doi = {10.1038/s41592-019-0686-2},
	language = {en},
	number = {3},
	urldate = {2021-11-19},
	journal = {Nature Methods},
	publisher = {Nature Publishing Group},
	author = {Virtanen, Pauli and Gommers, Ralf and Oliphant, Travis E. and Haberland, Matt and Reddy, Tyler and Cournapeau, David and Burovski, Evgeni and Peterson, Pearu and Weckesser, Warren and Bright, Jonathan and van der Walt, Stéfan J. and Brett, Matthew and Wilson, Joshua and Millman, K. Jarrod and Mayorov, Nikolay and Nelson, Andrew R. J. and Jones, Eric and Kern, Robert and Larson, Eric and Carey, C. J. and Polat, İlhan and Feng, Yu and Moore, Eric W. and VanderPlas, Jake and Laxalde, Denis and Perktold, Josef and Cimrman, Robert and Henriksen, Ian and Quintero, E. A. and Harris, Charles R. and Archibald, Anne M. and Ribeiro, Antônio H. and Pedregosa, Fabian and van Mulbregt, Paul},
	month = mar,
	year = {2020},
	note = {Bandiera\_abtest: a
Cc\_license\_type: cc\_by
Cg\_type: Nature Research Journals
Number: 3
Primary\_atype: Reviews
Subject\_term: Biophysical chemistry;Computational biology and bioinformatics;Technology
Subject\_term\_id: biophysical-chemistry;computational-biology-and-bioinformatics;technology},
	pages = {261--272},
}

@misc{reines_arrayapi_2024,
	title = {Python array {API} standard — {Python} array {API} standard 2024.12 documentation},
	author= {Reines, Athan and others},
	year = {2024},
	url = {https://data-apis.org/array-api/2024.12/},
	urldate = {2026-01-12},
}

@misc{brock_binsparse_2025,
	title = {Binsparse: {A} {Specification} for {Cross}-{Platform} {Storage} of {Sparse} {Matrices} and {Tensors}},
	shorttitle = {Binsparse},
	url = {http://arxiv.org/abs/2506.19175},
	doi = {10.48550/arXiv.2506.19175},
	language = {en},
	urldate = {2026-01-12},
	publisher = {arXiv},
	author = {Brock, Benjamin and Ahrens, Willow and Abbasi, Hameer and Davis, Timothy A. and Kim, Juni and Kitchen, James and Patty, Spencer and Virshup, Isaac and Welch, Erik},
	month = jun,
	year = {2025},
	note = {arXiv:2506.19175 [cs]},
}

@article{ralph_acm_2021,
	title = {{ACM} {SIGSOFT} {Empirical} {Standards} {Released}},
	volume = {46},
	issn = {0163-5948},
	url = {https://dl.acm.org/doi/10.1145/3437479.3437483},
	doi = {10.1145/3437479.3437483},
	number = {1},
	urldate = {2026-11-11},
	journal = {ACM SIGSOFT Software Engineering Notes},
	author = {Ralph, Paul},
	month = feb,
	year = {2021},
	pages = {19},
}

@misc{leskovec_snap_2014,
	title = {{SNAP} {Datasets}: {Stanford} {Large} {Network} {Dataset} {Collection}},
	url = {http://snap.stanford.edu/data},
	author = {Leskovec, Jure and Krevl, Andrej},
	month = jun,
	year = {2014},
}

@article{davis_university_2011,
	title = {The university of {Florida} sparse matrix collection},
	volume = {38},
	issn = {00983500},
	url = {http://dl.acm.org/citation.cfm?doid=2049662.2049663},
	doi = {10.1145/2049662.2049663},
	language = {en},
	number = {1},
	urldate = {2017-09-29},
	journal = {ACM Transactions on Mathematical Software},
	author = {Davis, Timothy A. and Hu, Yifan},
	month = nov,
	year = {2011},
	pages = {1--25},
}

@inproceedings{van_rijn_openml_2013,
	address = {Berlin, Heidelberg},
	title = {{OpenML}: {A} {Collaborative} {Science} {Platform}},
	isbn = {978-3-642-40994-3},
	shorttitle = {{OpenML}},
	doi = {10.1007/978-3-642-40994-3_46},
	language = {en},
	booktitle = {Machine {Learning} and {Knowledge} {Discovery} in {Databases}},
	publisher = {Springer},
	author = {van Rijn, Jan N. and Bischl, Bernd and Torgo, Luis and Gao, Bo and Umaashankar, Venkatesh and Fischer, Simon and Winter, Patrick and Wiswedel, Bernd and Berthold, Michael R. and Vanschoren, Joaquin},
	editor = {Blockeel, Hendrik and Kersting, Kristian and Nijssen, Siegfried and Železný, Filip},
	year = {2013},
	pages = {645--649},
}

@misc{dudek_efficient_2020,
	title = {Efficient {Contraction} of {Large} {Tensor} {Networks} for {Weighted} {Model} {Counting} through {Graph} {Decompositions}},
	url = {http://arxiv.org/abs/1908.04381},
	doi = {10.48550/arXiv.1908.04381},
	language = {en},
	urldate = {2026-02-12},
	publisher = {arXiv},
	author = {Dudek, Jeffrey M. and Dueñas-Osorio, Leonardo and Vardi, Moshe Y.},
	month = apr,
	year = {2020},
	note = {arXiv:1908.04381 [cs]},
}

@inproceedings{brahmakshatriya_taming_2021,
	address = {Valencia, Spain},
	title = {Taming the {Zoo}: {The} {Unified} {GraphIt} {Compiler} {Framework} for {Novel} {Architectures}},
	copyright = {https://doi.org/10.15223/policy-029},
	isbn = {978-1-6654-3333-4},
	shorttitle = {Taming the {Zoo}},
	url = {https://ieeexplore.ieee.org/document/9499863/},
	doi = {10.1109/ISCA52012.2021.00041},
	language = {en},
	urldate = {2026-11-11},
	booktitle = {2021 {ACM}/{IEEE} 48th {Annual} {International} {Symposium} on {Computer} {Architecture} ({ISCA})},
	publisher = {IEEE},
	author = {Brahmakshatriya, Ajay and Furst, Emily and Ying, Victor A. and Hsu, Claire and Hong, Changwan and Ruttenberg, Max and Zhang, Yunming and Jung, Dai Cheol and Richmond, Dustin and Taylor, Michael B. and Shun, Julian and Oskin, Mark and Sanchez, Daniel and Amarasinghe, Saman},
	month = jun,
	year = {2021},
	pages = {429--442},
}

@article{shun_ligra_2013,
	title = {Ligra: a lightweight graph processing framework for shared memory},
	volume = {48},
	issn = {0362-1340},
	shorttitle = {Ligra},
	url = {https://dl.acm.org/doi/10.1145/2517327.2442530},
	doi = {10.1145/2517327.2442530},
	number = {8},
	urldate = {2026-11-11},
	journal = {ACM SIGPLAN Notices},
	author = {Shun, Julian and Blelloch, Guy E.},
	month = feb,
	year = {2013},
	pages = {135--146},
}

@misc{sun_efficient_2026,
	title = {Efficient {Attention} {Mechanisms} for {Large} {Language} {Models}: {A} {Survey}},
	shorttitle = {Efficient {Attention} {Mechanisms} for {Large} {Language} {Models}},
	url = {http://arxiv.org/abs/2507.19595},
	doi = {10.48550/arXiv.2507.19595},
	language = {en},
	urldate = {2026-11-11},
	publisher = {arXiv},
	author = {Sun, Yutao and Li, Zhenyu and Zhang, Yike and Pan, Tengyu and Dong, Bowen and Guo, Yuyi and Wang, Jianyong},
	month = feb,
	year = {2026},
	note = {arXiv:2507.19595 [cs.CL]},
}

@article{shaikhha_optimizing_2024,
	title = {Optimizing {Nested} {Recursive} {Queries}},
	volume = {2},
	url = {https://dl.acm.org/doi/10.1145/3639271},
	doi = {10.1145/3639271},
	number = {1},
	urldate = {2026-11-11},
	journal = {Proceedings of the ACM on Management of Data},
	author = {Shaikhha, Amir and Suciu, Dan and Schleich, Maximilian and Ngo, Hung},
	month = mar,
	year = {2024},
	pages = {16:1--16:27},
}

@article{sundram_compiling_2024,
	title = {Compiling {Recurrences} over {Dense} and {Sparse} {Arrays}},
	volume = {8},
	url = {https://dl.acm.org/doi/10.1145/3649820},
	doi = {10.1145/3649820},
	number = {OOPSLA1},
	urldate = {2026-11-11},
	journal = {Proceedings of the ACM on Programming Languages},
	author = {Sundram, Shiv and Tariq, Muhammad Usman and Kjolstad, Fredrik},
	month = apr,
	year = {2024},
	pages = {103:250--103:275},
}

@article{welch_python-graphblaspython-graphblas_2024,
	title = {python-graphblas/python-graphblas: 2024.2.0},
	shorttitle = {python-graphblas/python-graphblas},
	url = {https://zenodo.org/records/10631255},
	doi = {10.5281/zenodo.10631255},
	urldate = {2026-11-11},
	publisher = {Zenodo},
	author = {Welch, Erik and Kitchen, Jim and Orazbayev, Sultan and ParticularMiner and Seibert, Stan and Zhang, William Zijie and Lugowski, Adam and Nguyen, Paul},
	month = feb,
	year = {2024},
}

@article{li_overview_2005,
	title = {An overview of {SuperLU}: {Algorithms}, implementation, and user interface},
	volume = {31},
	issn = {0098-3500},
	shorttitle = {An overview of {SuperLU}},
	url = {https://dl.acm.org/doi/10.1145/1089014.1089017},
	doi = {10.1145/1089014.1089017},
	number = {3},
	urldate = {2026-05-27},
	journal = {ACM Transactions on Mathematical Software (TOMS)},
	author = {Li, Xiaoye S.},
	month = sep,
	year = {2005},
	pages = {302--325},
}

@inproceedings{pandey_terrace_2021,
	address = {New York, NY, USA},
	series = {{SIGMOD} '21},
	title = {Terrace: {A} {Hierarchical} {Graph} {Container} for {Skewed} {Dynamic} {Graphs}},
	isbn = {978-1-4503-8343-1},
	shorttitle = {Terrace},
	url = {https://dl.acm.org/doi/10.1145/3448016.3457313},
	doi = {10.1145/3448016.3457313},
	urldate = {2026-11-11},
	booktitle = {Proceedings of the 2021 {International} {Conference} on {Management} of {Data}},
	publisher = {Association for Computing Machinery},
	author = {Pandey, Prashant and Wheatman, Brian and Xu, Helen and Buluc, Aydin},
	month = jun,
	year = {2021},
	pages = {1372--1385},
}

@misc{intel_mkl_2024,
	title = {Developer {Reference} for {Intel}® {oneAPI} {Math} {Kernel} {Library} for {Fortran}},
	author = {{Intel Corporation}},
	url = {https://www.intel.com/content/www/us/en/docs/onemkl/developer-reference-fortran/2024-0/overview.html},
	language = {en},
	month = apr,
	year = {2024},
}

@misc{fichte_model_2025,
	title = {The {Model} {Counting} {Competitions} 2021-2023},
	url = {http://arxiv.org/abs/2504.13842},
	doi = {10.48550/arXiv.2504.13842},
	urldate = {2026-11-09},
	publisher = {arXiv},
	author = {Fichte, Johannes K. and Hecher, Markus},
	month = jan,
	year = {2025},
	note = {arXiv:2504.13842 [cs.AI]},
}

@inproceedings{bik_compilation_1993,
	address = {New York, NY, USA},
	series = {{ICS} '93},
	title = {Compilation techniques for sparse matrix computations},
	isbn = {978-0-89791-600-4},
	url = {http://doi.org/10.1145/165939.166023},
	doi = {10.1145/165939.166023},
	urldate = {2021-09-10},
	booktitle = {Proceedings of the 7th international conference on {Supercomputing}},
	publisher = {Association for Computing Machinery},
	author = {Bik, Aart J. C. and Wijshoff, Harry A. G.},
	month = aug,
	year = {1993},
	pages = {416--424},
}

@article{vasilache_composable_nodate,
	title = {Composable and {Modular} {Code} {Generation} in {MLIR}},
	language = {en},
	author = {Vasilache, Nicolas and Zinenko, Oleksandr and Bik, Aart J C and Ravishankar, Mahesh and Raoux, Thomas and Belyaev, Alexander and Springer, Matthias and Gysi, Tobias and Caballero, Diego and Herhut, Stephan and Laurenzo, Stella and Cohen, Albert},
	journal = {arXiv preprint arXiv:2202.03293},
	year = {2022},
	pages = {43},
}

@misc{buluc_ubiquitous_2025,
	title = {The {Ubiquitous} {Sparse} {Matrix}-{Matrix} {Products}},
	url = {http://arxiv.org/abs/2508.04077},
	doi = {10.48550/arXiv.2508.04077},
	language = {en},
	urldate = {2026-10-26},
	publisher = {arXiv},
	author = {Buluç, Aydın},
	month = aug,
	year = {2025},
	note = {arXiv:2508.04077 [math.NA]},
}

@inproceedings{buluc_representation_2008,
	title = {On the representation and multiplication of hypersparse matrices},
	issn = {1530-2075},
	url = {https://ieeexplore.ieee.org/document/4536313},
	doi = {10.1109/IPDPS.2008.4536313},
	urldate = {2026-10-26},
	booktitle = {2008 {IEEE} {International} {Symposium} on {Parallel} and {Distributed} {Processing}},
	author = {Buluc, Aydin and Gilbert, John R.},
	month = apr,
	year = {2008},
	note = {ISSN: 1530-2075},
	pages = {1--11},
}

@inproceedings{blacher_einsum_2024,
	title = {Einsum {Benchmark}: {Enabling} the {Development} of {Next}-{Generation} {Tensor} {Execution} {Engines}},
	volume = {37},
	url = {https://proceedings.neurips.cc/paper_files/paper/2024/file/b1bbfdb9197bfc819a52c34dce493f85-Paper-Datasets_and_Benchmarks_Track.pdf},
	doi = {10.52202/079017-3111},
	booktitle = {Advances in {Neural} {Information} {Processing} {Systems}},
	publisher = {Curran Associates, Inc.},
	author = {Blacher, Mark and Staudt, Christoph and Klaus, Julien and Wenig, Maurice and Merk, Niklas and Breuer, Alexander and Engel, Max and Laue, Sören and Giesen, Joachim},
	editor = {Globerson, A. and Mackey, L. and Belgrave, D. and Fan, A. and Paquet, U. and Tomczak, J. and Zhang, C.},
	year = {2024},
	pages = {98033--98048},
}

@article{dias_sparseauto_2024,
	title = {{SparseAuto}: {An} {Auto}-scheduler for {Sparse} {Tensor} {Computations} using {Recursive} {Loop} {Nest} {Restructuring}},
	volume = {8},
	shorttitle = {{SparseAuto}},
	url = {https://dl.acm.org/doi/10.1145/3689730},
	doi = {10.1145/3689730},
	number = {OOPSLA2},
	urldate = {2026-05-27},
	journal = {Proceedings of the ACM on Programming Languages},
	author = {Dias, Adhitha and Anderson, Logan and Sundararajah, Kirshanthan and Pelenitsyn, Artem and Kulkarni, Milind},
	month = oct,
	year = {2024},
	pages = {290:527--290:556},
}

@article{deeds_galley_2025,
	title = {Galley: {Modern} {Query} {Optimization} for {Sparse} {Tensor} {Programs}},
	volume = {3},
	shorttitle = {Galley},
	url = {https://doi.org/10.1145/3725301},
	doi = {10.1145/3725301},
	number = {3},
	urldate = {2026-01-12},
	journal = {Proc. ACM Manag. Data},
	author = {Deeds, Kyle and Ahrens, Willow and Balazinska, Magdalena and Suciu, Dan},
	month = jun,
	year = {2025},
	pages = {164:1--164:24},
}

@article{schleich_optimizing_2023,
	title = {Optimizing {Tensor} {Programs} on {Flexible} {Storage}},
	volume = {1},
	url = {https://doi.org/10.1145/3588717},
	doi = {10.1145/3588717},
	number = {1},
	urldate = {2024-04-24},
	journal = {Proceedings of the ACM on Management of Data},
	author = {Schleich, Maximilian and Shaikhha, Amir and Suciu, Dan},
	month = may,
	year = {2023},
	pages = {37:1--37:27},
}

@article{ghorbani_compiling_2023,
	title = {Compiling {Structured} {Tensor} {Algebra}},
	volume = {7},
	url = {https://dl.acm.org/doi/10.1145/3622804},
	doi = {10.1145/3622804},
	number = {OOPSLA2},
	urldate = {2024-04-24},
	journal = {Proceedings of the ACM on Programming Languages},
	author = {Ghorbani, Mahdi and Huot, Mathieu and Hashemian, Shideh and Shaikhha, Amir},
	month = oct,
	year = {2023},
	pages = {229:204--229:233},
}

@article{bik_compiler_2022,
	title = {Compiler {Support} for {Sparse} {Tensor} {Computations} in {MLIR}},
	volume = {19},
	issn = {1544-3566},
	url = {https://dl.acm.org/doi/10.1145/3544559},
	doi = {10.1145/3544559},
	number = {4},
	urldate = {2024-04-24},
	journal = {ACM Transactions on Architecture and Code Optimization},
	author = {Bik, Aart and Koanantakool, Penporn and Shpeisman, Tatiana and Vasilache, Nicolas and Zheng, Bixia and Kjolstad, Fredrik},
	month = sep,
	year = {2022},
	pages = {50:1--50:25},
}

@inproceedings{ahrens_autoscheduling_2022,
	address = {New York, NY, USA},
	series = {{PLDI}},
	title = {Autoscheduling for sparse tensor algebra with an asymptotic cost model},
	copyright = {All rights reserved},
	isbn = {978-1-4503-9265-5},
	url = {https://doi.org/10.1145/3519939.3523442},
	doi = {10.1145/3519939.3523442},
	urldate = {2022-07-21},
	booktitle = {Proceedings of the 43rd {ACM} {SIGPLAN} {International} {Conference} on {Programming} {Language} {Design} and {Implementation}},
	publisher = {Association for Computing Machinery},
	author = {Ahrens, Willow and Kjolstad, Fredrik and Amarasinghe, Saman},
	month = jun,
	year = {2022},
	pages = {269--285},
}

@inproceedings{kjolstad_tensor_2019,
	series = {{CGO}},
	title = {Tensor {Algebra} {Compilation} with {Workspaces}},
	copyright = {All rights reserved},
	url = {https://doi.org/10.1109/CGO.2019.8661185},
	doi = {10.1109/CGO.2019.8661185},
	booktitle = {2019 {IEEE}/{ACM} {International} {Symposium} on {Code} {Generation} and {Optimization} ({CGO})},
	publisher = {CGO},
	author = {Kjolstad, Fredrik and Ahrens, Willow and Kamil, Shoaib and Amarasinghe, Saman},
	month = feb,
	year = {2019},
	pages = {180--192},
}

@article{henry_compilation_2021,
	title = {Compilation of sparse array programming models},
	volume = {5},
	url = {https://doi.org/10.1145/3485505},
	doi = {10.1145/3485505},
	number = {OOPSLA},
	urldate = {2021-11-12},
	journal = {Proceedings of the ACM on Programming Languages},
	author = {Henry, Rawn and Hsu, Olivia and Yadav, Rohan and Chou, Stephen and Olukotun, Kunle and Amarasinghe, Saman and Kjolstad, Fredrik},
	month = oct,
	year = {2021},
	pages = {128:1--128:29},
}

@inproceedings{kjolstad_taco_2017,
	address = {Urbana-Champaign, IL, USA},
	series = {{ASE} 2017},
	title = {taco: a tool to generate tensor algebra kernels},
	isbn = {978-1-5386-2684-9},
	shorttitle = {taco},
	urldate = {2021-09-10},
	booktitle = {Proceedings of the 32nd {IEEE}/{ACM} {International} {Conference} on {Automated} {Software} {Engineering}},
	publisher = {IEEE Press},
	author = {Kjolstad, Fredrik and Chou, Stephen and Lugato, David and Kamil, Shoaib and Amarasinghe, Saman},
	month = oct,
	year = {2017},
	pages = {943--948},
}

@article{langr_evaluation_2016,
	title = {Evaluation {Criteria} for {Sparse} {Matrix} {Storage} {Formats}},
	volume = {27},
	issn = {1558-2183},
	url = {https://ieeexplore.ieee.org/document/7036061},
	doi = {10.1109/TPDS.2015.2401575},
	number = {2},
	urldate = {2026-10-21},
	journal = {IEEE Transactions on Parallel and Distributed Systems},
	author = {Langr, Daniel and Tvrdík, Pavel},
	month = feb,
	year = {2016},
	pages = {428--440},
}

@inproceedings{won_waco_2023,
	address = {Vancouver BC Canada},
	title = {{WACO}: {Learning} {Workload}-{Aware} {Co}-optimization of the {Format} and {Schedule} of a {Sparse} {Tensor} {Program}},
	isbn = {978-1-4503-9916-6},
	shorttitle = {{WACO}},
	url = {https://dl.acm.org/doi/10.1145/3575693.3575742},
	doi = {10.1145/3575693.3575742},
	language = {en},
	urldate = {2023-08-17},
	booktitle = {Proceedings of the 28th {ACM} {International} {Conference} on {Architectural} {Support} for {Programming} {Languages} and {Operating} {Systems}, {Volume} 2},
	publisher = {ACM},
	author = {Won, Jaeyeon and Mendis, Charith and Emer, Joel S. and Amarasinghe, Saman},
	month = jan,
	year = {2023},
	pages = {920--934},
}

@inproceedings{qu_autosparse_2024,
	title = {{AutoSparse}: {A} {Source}-to-{Source} {Format} and {Schedule} {Auto}-{Tuning} {Framework} for {Sparse} {Tensor} {Program}},
	booktitle = {2024 IEEE 42nd International Conference on Computer Design (ICCD)},
	isbn = {979-8-3503-8040-8},
	shorttitle = {{AutoSparse}},
	url = {https://www.computer.org/csdl/proceedings-article/iccd/2024/804000a504/23b5ntSreDK},
	doi = {10.1109/ICCD63220.2024.00083},
	language = {English},
	urldate = {2025-01-14},
	publisher = {IEEE Computer Society},
	author = {Qu, Xiangjun and Gong, Lei and Lou, Wenqi and Cheng, Qianyu and Chen, Xianglan and Wang, Chao and Zhou, Xuehai},
	month = nov,
	year = {2024},
	pages = {504--512},
}

@article{vuduc_oski:_2005,
	title = {{OSKI}: {A} library of automatically tuned sparse matrix kernels},
	volume = {16},
	issn = {1742-6596},
	shorttitle = {{OSKI}},
	url = {https://doi.org/10.1088/1742-6596/16/1/071},
	doi = {10.1088/1742-6596/16/1/071},
	language = {en},
	urldate = {2021-09-10},
	journal = {Journal of Physics: Conference Series},
	publisher = {IOP Publishing},
	author = {Vuduc, Richard and Demmel, James W. and Yelick, Katherine A.},
	month = jan,
	year = {2005},
	pages = {521--530},
}

@article{strout_sparse_2018,
	title = {The {Sparse} {Polyhedral} {Framework}: {Composing} {Compiler}-{Generated} {Inspector}-{Executor} {Code}},
	volume = {106},
	issn = {1558-2256},
	shorttitle = {The {Sparse} {Polyhedral} {Framework}},
	url = {https://ieeexplore.ieee.org/document/8436444},
	doi = {10.1109/JPROC.2018.2857721},
	number = {11},
	urldate = {2026-10-21},
	journal = {Proceedings of the IEEE},
	author = {Strout, Michelle Mills and Hall, Mary and Olschanowsky, Catherine},
	month = nov,
	year = {2018},
	pages = {1921--1934},
}

@article{dongarra_iterative_2001,
	title = {An {Iterative} {Solver} {Benchmark}},
	volume = {9},
	copyright = {http://creativecommons.org/licenses/by/3.0/},
	issn = {1058-9244, 1875-919X},
	url = {https://onlinelibrary.wiley.com/doi/10.1155/2001/527931},
	doi = {10.1155/2001/527931},
	language = {en},
	number = {4},
	urldate = {2026-10-21},
	journal = {Scientific Programming},
	author = {Dongarra, Jack and Eijkhout, Victor and Vorst, Henk Van Der},
	month = jan,
	year = {2001},
	pages = {223--231},
}

@misc{sandia_graph500_2017,
	title = {Benchmark {Specification} - {Graph} 500},
	url = {https://graph500.org/?page_id=12},
    author = {Murphy, Richard C. and Wheeler, Kyle B. and Barrett, Brian W. and
Ang, James A.},
	language = {en-US},
	urldate = {2026-10-21},
	month = mar,
	year = {2017},
}

@article{saad_spark_1990,
	title = {{SPARK}: a benchmark package for sparse computations},
	volume = {18},
	issn = {0163-5964},
	shorttitle = {{SPARK}},
	url = {https://dl.acm.org/doi/10.1145/255129.255162},
	doi = {10.1145/255129.255162},
	number = {3b},
	urldate = {2026-10-21},
	journal = {ACM SIGARCH Computer Architecture News},
	author = {Saad, Youcef and Wijshoff, Harry A. G.},
	month = jun,
	year = {1990},
	pages = {239--253},
}

@inproceedings{saad_benchmark_1988,
	address = {New York, NY, USA},
	series = {{ICS} '88},
	title = {A benchmark package for sparse matrix computations},
	isbn = {978-0-89791-272-3},
	url = {https://dl.acm.org/doi/10.1145/55364.55412},
	doi = {10.1145/55364.55412},
	urldate = {2026-10-21},
	booktitle = {Proceedings of the 2nd international conference on {Supercomputing}},
	publisher = {Association for Computing Machinery},
	author = {Saad, Y. and Wijshoff, H. A. G.},
	month = jun,
	year = {1988},
	pages = {500--509},
}

@incollection{boisvert_matrix_1997,
	address = {Boston, MA},
	title = {Matrix {Market}: a web resource for test matrix collections},
	isbn = {978-1-5041-2940-4},
	shorttitle = {Matrix {Market}},
	url = {https://doi.org/10.1007/978-1-5041-2940-4_9},
	doi = {10.1007/978-1-5041-2940-4_9},
	language = {en},
	urldate = {2026-10-21},
	booktitle = {Quality of {Numerical} {Software}: {Assessment} and enhancement},
	publisher = {Springer US},
	author = {Boisvert, Ronald F. and Pozo, Roldan and Remington, Karin and Barrett, Richard F. and Dongarra, Jack J.},
	editor = {Boisvert, Ronald F.},
	year = {1997},
	pages = {125--137},
}

@article{duff_sparse_1982,
	title = {Sparse matrix test problems},
	volume = {17},
	issn = {0163-5778},
	url = {https://dl.acm.org/doi/10.1145/1057588.1057590},
	doi = {10.1145/1057588.1057590},
	number = {2},
	urldate = {2026-10-21},
	journal = {ACM SIGNUM Newsletter},
	author = {Duff, Iain and Grimes, Roger and Lewis, John and Poole, Bill},
	month = jun,
	year = {1982},
	pages = {22},
}

@book{saad2003iterative,
  author    = {Yousef Saad},
  title     = {Iterative Methods for Sparse Linear Systems},
  publisher = {SIAM},
  year      = {2003},
  edition   = {2},
  doi       = {10.1137/1.9780898718003}
}

@article{kolda_tensor_2009,
	title = {Tensor {Decompositions} and {Applications}},
	volume = {51},
	issn = {0036-1445},
	url = {https://doi.org/10.1137/07070111X},
	doi = {10.1137/07070111X},
	number = {3},
	urldate = {2021-09-10},
	journal = {SIAM Review},
	publisher = {Society for Industrial and Applied Mathematics},
	author = {Kolda, Tamara G. and Bader, Brett W.},
	month = aug,
	year = {2009},
	pages = {455--500},
}

@inproceedings{stathis_d-sab_2003,
	address = {Berlin, Heidelberg},
	series = {Lecture {Notes} in {Computer} {Science}},
	title = {D-{SAB}: {A} {Sparse} {Matrix} {Benchmark} {Suite}},
	isbn = {978-3-540-45145-7},
	shorttitle = {D-{SAB}},
	doi = {10.1007/978-3-540-45145-7_52},
	language = {en},
	booktitle = {Parallel {Computing} {Technologies}},
	publisher = {Springer},
	author = {Stathis, Pyrrhos and Vassiliadis, Stamatis and Cotofana, Sorin},
	editor = {Malyshkin, Victor E.},
	year = {2003},
	pages = {549--554},
}

@misc{noauthor_sparsebench_nodate,
	title = {{SparseBench} home page},
	url = {https://netlib.org/benchmark/sparsebench/},
	urldate = {2023-06-13},
}

@misc{beamer_gap_2017,
	title = {The {GAP} {Benchmark} {Suite}},
	url = {http://arxiv.org/abs/1508.03619},
	language = {en},
	urldate = {2023-06-13},
	publisher = {arXiv},
	author = {Beamer, Scott and Asanović, Krste and Patterson, David},
	month = may,
	year = {2017},
	note = {arXiv:1508.03619 [cs]},
}

@article{higham_accuracy_1993,
	title = {The {Accuracy} of {Floating} {Point} {Summation}},
	volume = {14},
	issn = {1064-8275},
	url = {https://epubs.siam.org/doi/abs/10.1137/0914050},
	doi = {10.1137/0914050},
	number = {4},
	urldate = {2018-06-21},
	journal = {SIAM Journal on Scientific Computing},
	author = {Higham, N.},
	month = jul,
	year = {1993},
	pages = {783--799},
}

@misc{smith_frostt_2017,
	title = {{FROSTT}: {The} {Formidable} {Repository} of {Open} {Sparse} {Tensors} and {Tools}},
	url = {http://frostt.io/},
	author = {Smith, Shaden and Choi, Jee W. and Li, Jiajia and Vuduc, Richard and Park, Jongsoo and Liu, Xing and Karypis, George},
	year = {2017},
}

@article{li_pasta_2019,
	title = {{PASTA}: a parallel sparse tensor algorithm benchmark suite},
	volume = {1},
	issn = {2524-4930},
	shorttitle = {{PASTA}},
	url = {https://doi.org/10.1007/s42514-019-00012-w},
	doi = {10.1007/s42514-019-00012-w},
	language = {en},
	number = {2},
	urldate = {2020-05-12},
	journal = {CCF Transactions on High Performance Computing},
	author = {Li, Jiajia and Ma, Yuchen and Wu, Xiaolong and Li, Ang and Barker, Kevin},
	month = aug,
	year = {2019},
	pages = {111--130},
}

@inproceedings{zhang_gamma_2021,
	address = {Virtual USA},
	title = {Gamma: leveraging {Gustavson}’s algorithm to accelerate sparse matrix multiplication},
	isbn = {978-1-4503-8317-2},
	shorttitle = {Gamma},
	url = {https://dl.acm.org/doi/10.1145/3445814.3446702},
	doi = {10.1145/3445814.3446702},
	language = {en},
	urldate = {2024-04-19},
	booktitle = {Proceedings of the 26th {ACM} {International} {Conference} on {Architectural} {Support} for {Programming} {Languages} and {Operating} {Systems}},
	publisher = {ACM},
	author = {Zhang, Guowei and Attaluri, Nithya and Emer, Joel S. and Sanchez, Daniel},
	month = apr,
	year = {2021},
	pages = {687--701},
}

@article{suitesparse_graphblas,
author = {Davis, Timothy A.},
title = {Algorithm~1037: SuiteSparse:GraphBLAS: Parallel Graph Algorithms in the Language of Sparse Linear Algebra},
year = {2023},
issue_date = {September 2023},
publisher = {Association for Computing Machinery},
address = {New York, NY, USA},
volume = {49},
number = {3},
issn = {0098-3500},
url = {https://doi.org/10.1145/3577195},
doi = {10.1145/3577195},
journal = {ACM Trans. Math. Softw.},
month = sep,
articleno = {28},
numpages = {30}
}

@INPROCEEDINGS{lagraph,
  author={Mattson, Tim and Davis, Timothy A. and Kumar, Manoj and Buluc, Aydin and McMillan, Scott and Moreira, Jose and Yang, Carl},
  booktitle={2019 IEEE International Parallel and Distributed Processing Symposium Workshops (IPDPSW)}, 
  title={LAGraph: A Community Effort to Collect Graph Algorithms Built on Top of the GraphBLAS}, 
  year={2019},
  volume={},
  number={},
  pages={276-284},
  doi={10.1109/IPDPSW.2019.00053}}

@book{graph_algos_in_la,
author = {Kepner, Jeremy and Gilbert, John},editor = {Jeremy Kepner and John Gilbert},
title = {Graph Algorithms in the Language of Linear Algebra},
publisher = {Society for Industrial and Applied Mathematics},
year = {2011},
doi = {10.1137/1.9780898719918},
address = {},
edition   = {},
URL = {https://epubs.siam.org/doi/abs/10.1137/1.9780898719918},
eprint = {https://epubs.siam.org/doi/pdf/10.1137/1.9780898719918}
}

@INPROCEEDINGS{dibella_2d,
  author={Guidi, Giulia and Selvitopi, Oguz and Ellis, Marquita and Oliker, Leonid and Yelick, Katherine and Buluç, Aydın},
  booktitle={2021 IEEE International Parallel and Distributed Processing Symposium (IPDPS)}, 
  title={Parallel String Graph Construction and Transitive Reduction for De Novo Genome Assembly}, 
  year={2021},
  volume={},
  number={},
  pages={517-526},
  doi={10.1109/IPDPS49936.2021.00060}}

@inproceedings{fast_sv,
author = {Yongzhe Zhang and Ariful Azad and Zhenjiang Hu},
title = {FastSV: A Distributed-Memory Connected Component Algorithm with Fast Convergence},
booktitle = {Proceedings of the 2020 SIAM Conference on Parallel Processing for Scientific Computing (PP)},
chapter = {},
pages = {46-57},
year = {2020},
doi = {10.1137/1.9781611976137.5},
URL = {https://epubs.siam.org/doi/abs/10.1137/1.9781611976137.5},
eprint = {https://epubs.siam.org/doi/pdf/10.1137/1.9781611976137.5}
}

@software{saps_github_2026,
	title = {{SparseArrayProgrammingSuite}},
	author = {{SAPS Contributors}},
	year = {2026},
	publisher = {GitHub},
	url = {https://github.com/SparseArrayProgrammingSuite/SparseArrayProgrammingSuite},
	urldate = {2026-12-20},
}

@misc{saps_website_2026,
	title = {{Sparse} {Array} {Programming} {Suite}},
	author = {{SAPS Contributors}},
	year = {2026},
	howpublished = {\url{https://sparsearrayprogrammingsuite.github.io/}},
	url = {https://sparsearrayprogrammingsuite.github.io/},
	urldate = {2026-12-20},
}

@misc{saps_zenodo_2026,
	title = {{ArrayProgrammingSuite} Zenodo Community},
	author = {{SAPS Contributors}},
	year = {2026},
	publisher = {Zenodo},
	howpublished = {\url{https://zenodo.org/communities/array}},
	url = {https://zenodo.org/communities/array},
	note = {Accessed 2026-12-19},
}

@article{achlioptas2003database,
  author        = {Dimitris Achlioptas},
  title         = {{Database-Friendly Random Projections: Johnson-Lindenstrauss with Binary Coins}},
  journal       = {Journal of Computer and System Sciences},
  year          = {2003},
  doi           = {10.1016/S0022-0000(03)00025-4},
}

@misc{ahrens2025cs,
  author        = {Willow Ahrens and Alvin Shi},
  title         = {{CS 18.335 Final Project: CP Decomposition}},
  year          = {2025},
  url           = {https://github.com/willow-ahrens/18.335FinalProject/blob/submit/TFGDCANDECOMP.py},
}

@inproceedings{ahrens2025finch,
  author        = {W. Ahrens and T. Collin and R. Patel and K. Deeds and C. Hong and S. Amarasinghe},
  title         = {{Finch: Sparse and Structured Tensor Programming with Control Flow}},
  booktitle     = {Proc. ACM Program. Lang. OOPSLA},
  year          = {2025},
  url           = {https://dl.acm.org/doi/pdf/10.1145/3720473},
}

@misc{allard2018markov,
  author        = {Guy Allard},
  title         = {{markov\_clustering}},
  year          = {2018},
  url           = {https://github.com/GuyAllard/markov_clustering},
}

@misc{asano2021pass,
  author        = {Yuki M. Asano and Christian Rupprecht and Andrew Zisserman and Andrea Vedaldi},
  title         = {{PASS: An ImageNet replacement for self-supervised pretraining without humans}},
  year          = {2021},
  howpublished  = {NeurIPS Datasets and Benchmarks},
  url           = {https://arxiv.org/abs/2109.13228},
}

@misc{aumuller2019puffinn,
  author        = {Martin Aumüller and Tobias Christiani and Rasmus Pagh and Michael Vesterli},
  title         = {{PUFFINN: Parameterless and Universally Fast FInding of Nearest Neighbors}},
  year          = {2019},
  url           = {https://arxiv.org/abs/1906.12211},
}

@article{banerjee2016edge,
  author        = {Madhurima Banerjee and Samir Kumar Bandyopadhyay},
  title         = {{Edge Detection of MRI Images - A Review}},
  journal       = {European Journal of Pharmaceutical and Medical Research},
  volume        = {3},
  number        = {10},
  pages         = {136--140},
  year          = {2016},
  url           = {https://www.researchgate.net/publication/310464068_EDGE_DETECTION_OF_MRI_IMAGES_-A_REVIEW},
}

@misc{barrett1994templates,
  author        = {Richard Barrett and Michael Berry and Tony F. Chan and James Demmel and June Donato and Jack Dongarra and Victor Eijkhout and Roldan Pozo and Charles Romine and Henk van der Vorst},
  title         = {{Templates for the Solution of Linear Systems: Building Blocks for Iterative Methods}},
  publisher     = {SIAM},
  year          = {1994},
  doi           = {10.1137/1.9781611971538},
  url           = {https://www.netlib.org/templates/templates.pdf},
}

@article{bartels1969simplex,
  author        = {Richard H. Bartels and Gene H. Golub},
  title         = {{The simplex method of linear programming using LU decomposition}},
  journal       = {Communications of the ACM},
  publisher     = {Association for Computing Machinery (ACM)},
  volume        = {12},
  number        = {5},
  pages         = {266--268},
  year          = {1969},
  doi           = {10.1145/362946.362974},
  url           = {https://doi.org/10.1145/362946.362974},
}

@misc{bawa2005lsh,
  author        = {Mayank Bawa and Tyson Condie and Prasanna Ganesan},
  title         = {{LSH Forest: Self-Tuning Indexes for Similarity Search}},
  year          = {2005},
  url           = {https://www.cs.princeton.edu/courses/archive/spring06/cos592/bib/LSHForest-bawa05.pdf},
}

@article{bell2022pyamg,
  author        = {Nathan Bell and Luke N. Olson and Jacob Schroder},
  title         = {{PyAMG: Algebraic Multigrid Solvers in Python}},
  journal       = {Journal of Open Source Software},
  volume        = {7},
  number        = {72},
  pages         = {4142},
  year          = {2022},
  doi           = {10.21105/joss.04142},
  url           = {https://doi.org/10.21105/joss.04142},
}

@misc{boutsidis2010random,
  author        = {Christos Boutsidis and Anastasios Zouzias and Petros Drineas},
  title         = {{Random Projections for $k$-means Clustering}},
  year          = {2010},
  howpublished  = {arXiv:1011.4632},
  eprint        = {1011.4632},
  archiveprefix = {arXiv},
  url           = {https://arxiv.org/abs/1011.4632},
}

@misc{brin1998anatomy,
  author        = {Sergey Brin and Lawrence Page},
  title         = {{The anatomy of a large-scale hypertextual Web search engine}},
  pages         = {107--117},
  year          = {1998},
  howpublished  = {Computer Networks and ISDN Systems},
  doi           = {10.1016/S0169-7552(98)00110-X},
  url           = {https://doi.org/10.1016/S0169-7552(98)00110-X},
}

@misc{burkardt2022bdf,
  author        = {John Burkardt},
  title         = {{BDF2: Backward Differentiation Formula of Order 2}},
  year          = {2022},
  url           = {https://people.sc.fsu.edu/~jburkardt/py_src/bdf2/bdf2.py},
}

@misc{chahlaoui2002benchmark,
  author        = {Younès Chahlaoui and Paul Van Dooren},
  title         = {{Benchmark examples for model reduction of linear time invariant dynamical systems}},
  year          = {2002},
  url           = {https://www.slicot.org/20-site/126-benchmark-examples-for-model-reduction},
}

@misc{chahlaoui2002slicot,
  author        = {Younès Chahlaoui and Paul Van Dooren},
  title         = {{SLICOT benchmark examples for model reduction}},
  year          = {2002},
  url           = {https://www.slicot.org/20-site/126-benchmark-examples-for-model-reduction},
}

@misc{charikar2002similarity,
  author        = {Moses S. Charikar},
  title         = {{Similarity Estimation Techniques from Rounding Algorithms}},
  year          = {2002},
  doi           = {10.1145/509907.509965},
  url           = {https://www.cs.princeton.edu/courses/archive/spring04/cos598B/bib/CharikarEstim.pdf},
}

@article{chen2020pangolin,
  author        = {Xuhao Chen and Roshan Dathathri and Gurbinder Gill and Keshav Pingali},
  title         = {{Pangolin: An Efficient and Flexible Graph Mining System on CPU and GPU}},
  journal       = {Proc. VLDB Endow.},
  address       = {VLDB Endowment},
  volume        = {13},
  number        = {8},
  year          = {2020},
  url           = {https://www.vldb.org/pvldb/vol13/p1190-chen.pdf},
}

@inproceedings{chen2021sandslash,
  author        = {Xuhao Chen and Roshan Dathathri and Gurbinder Gill and Loc Hoang and Keshav Pingali},
  title         = {{Sandslash}},
  booktitle     = {Proceedings of the 35th ACM International Conference on Supercomputing},
  year          = {2021},
  url           = {https://doi.org/10.1145/3447818.3460359},
}

@misc{chen2024graphminer,
  author        = {Xuhao Chen},
  title         = {{GraphMiner: k-Clique Listing reference counts}},
  year          = {2024},
  url           = {https://github.com/chenxuhao/GraphMiner/blob/2a76e3f612e40e46a821d603ca11d10fcbc63ddd/src/clique/README.md},
}

@misc{chen2024graphminera,
  author        = {Xuhao Chen},
  title         = {{GraphMiner: Triangle Counting reference counts}},
  year          = {2024},
  url           = {https://github.com/chenxuhao/GraphMiner/blob/2a76e3f612e40e46a821d603ca11d10fcbc63ddd/src/triangle/README.md},
}

@article{cockayne2021probabilistic,
  author        = {J. Cockayne and I. C. F. Ipsen and C. J. Oates and T. W. Reid},
  title         = {{Probabilistic iterative methods for linear systems}},
  journal       = {J. Mach. Learn. Res.},
  volume        = {22},
  pages         = {1--34},
  year          = {2021},
  url           = {https://www.jmlr.org/papers/volume22/21-0031/21-0031.pdf},
}

@misc{contributors2024revised,
  author        = {{Wikipedia contributors}},
  title         = {{Revised simplex method}},
  year          = {2024},
  howpublished  = {Wikipedia, The Free Encyclopedia, San Francisco},
}

@misc{contributors2025page,
  author        = {{GeeksforGeeks contributors}},
  title         = {{Page Rank Algorithm and Implementation}},
  year          = {2025},
  url           = {https://www.geeksforgeeks.org/python/page-rank-algorithm-implementation/},
}

@misc{contributors2025qasmbench,
  author        = {{QASMBench Contributors}},
  title         = {{QASMBench}},
  year          = {2025},
  url           = {https://github.com/pnnl/QASMBench/tree/357b942396d5c2b7cbc1c229c585a6ef5ccaebac},
}

@misc{contributors2025random,
  author        = {{scikit-learn contributors}},
  title         = {{Random projection implementation reference}},
  year          = {2025},
  url           = {https://github.com/scikit-learn/scikit-learn/blob/d3898d9d57aeb1e960d266613a2e31b07bca39d7/sklearn/random_projection.py#L615},
}

@misc{contributors2025tensorly,
  author        = {{Tensorly Contributors}},
  title         = {{Tensorly}},
  year          = {2025},
  url           = {https://github.com/tensorly/tensorly/blob/main/tensorly/decomposition/_tucker.py},
}

@misc{contributors2026psi,
  author        = {{Psi4 Contributors}},
  title         = {{Psi4 libdpd: direct product table (init.cc, lines 185-197)}},
  year          = {2026},
  url           = {https://github.com/psi4/psi4/blob/64fc54046ff5a91733b1f386417286a05621f44e/psi4/src/psi4/libdpd/init.cc#L185-L197},
}

@article{dantzig1954product,
  author        = {George B. Dantzig and Wm. Orchard-Hays},
  title         = {{The product form for the inverse in the simplex method}},
  journal       = {Mathematical Tables and Other Aids to Computation},
  volume        = {8},
  number        = {46},
  pages         = {64--67},
  year          = {1954},
  doi           = {10.1090/S0025-5718-1954-0061469-8},
  url           = {https://doi.org/10.1090/S0025-5718-1954-0061469-8},
}

@article{dubinski1996using,
  author        = {John Dubinski and J. Christopher Mihos and Lars Hernquist},
  title         = {{Using Tidal Tails to Probe Dark Matter Halos}},
  journal       = {The Astrophysical Journal},
  volume        = {462},
  pages         = {576},
  year          = {1996},
  doi           = {10.1086/177174},
}

@misc{dufour2024dense,
  author        = {Oscar Dufour and Huu-Tu Dang and Jakob Cordes and Raphael Korbmacher and Benoit Gaudou and Mohcine Chraibi and Alexandre Nicolas and Antoine Tordeux},
  title         = {{Dense Crowd Dynamics and Pedestrian Trajectories: A Multiscale Field Study at the Fête des Lumières in Lyon}},
  publisher     = {Zenodo},
  year          = {2024},
  url           = {https://zenodo.org/records/13830435},
}

@article{dufour2025dense,
  author        = {Oscar Dufour and Huu-Tu Dang and Jakob Cordes and Raphael Korbmacher and Mohcine Chraibi and Benoit Gaudou and Alexandre Nicolas and Antoine Tordeux},
  title         = {{Dense Crowd Dynamics and Pedestrian Trajectories: A Multiscale Field Dataset from the Festival of Lights in Lyon}},
  journal       = {Scientific Data},
  volume        = {12},
  pages         = {718},
  year          = {2025},
  doi           = {10.1038/s41597-025-04732-3},
}

@article{fichte2021model,
  author        = {Johannes K. Fichte and Markus Hecher and Florim Hamiti},
  title         = {{The Model Counting Competition 2020}},
  journal       = {ACM Journal of Experimental Algorithmics},
  year          = {2021},
  doi           = {10.1145/3459080},
  url           = {https://doi.org/10.1145/3459080},
}

@misc{frankle2018lottery,
  author        = {Jonathan Frankle and Michael Carbin},
  title         = {{The Lottery Ticket Hypothesis: Finding Sparse, Trainable Neural Networks}},
  year          = {2018},
  howpublished  = {arXiv:1803.03635},
  eprint        = {1803.03635},
  archiveprefix = {arXiv},
  url           = {https://arxiv.org/abs/1803.03635},
}

@article{gay1985electronic,
  author        = {David M. Gay},
  title         = {{Electronic mail distribution of linear programming test problems}},
  journal       = {Mathematical Programming Society COAL Newsletter},
  volume        = {13},
  pages         = {10--12},
  year          = {1985},
}

@misc{grover2020mnist,
  author        = {Divas Grover and Behrad Toghi},
  title         = {{MNIST Dataset Classification Utilizing k-NN Classifier with Modified Sliding-window Metric}},
  year          = {2020},
  doi           = {10.1007/978-3-030-17798-0_47},
}

@article{hegland1992block,
  author        = {M. Hegland and P. E. Saylor},
  title         = {{Block Jacobi Preconditioning of the Conjugate Gradient Method on a Vector Processor}},
  journal       = {International Journal of Computer Mathematics},
  volume        = {44},
  number        = {1-4},
  pages         = {71--89},
  year          = {1992},
  doi           = {10.1080/00207169208804096},
}

@misc{hsiao2024derivation,
  author        = {Yen-Che Hsiao and Rongting Yue and Abhishek Dutta},
  title         = {{Derivation of Back-propagation for Graph Convolutional Networks using Matrix Calculus and its Application to Explainable Artificial Intelligence}},
  year          = {2024},
  howpublished  = {arXiv:2408.01408},
  eprint        = {2408.01408},
  archiveprefix = {arXiv},
  url           = {https://arxiv.org/abs/2408.01408},
}

@misc{hu2020open,
  author        = {Weihua Hu and Matthias Fey and Marinka Zitnik and Yuxiao Dong and Hongyu Ren and Bowen Liu and Michele Catasta and Jure Leskovec},
  title         = {{Open Graph Benchmark: Datasets for Machine Learning on Graphs}},
  year          = {2020},
  howpublished  = {arXiv:2005.00687},
  eprint        = {2005.00687},
  archiveprefix = {arXiv},
  url           = {https://arxiv.org/abs/2005.00687},
}

@misc{images2016ixi,
  author        = {IXI - Information eXtraction from Images},
  title         = {{IXI Dataset}},
  year          = {2016},
  url           = {https://brain-development.org/ixi-dataset/},
}

@misc{kipf2016semi,
  author        = {Thomas N. Kipf and Max Welling},
  title         = {{Semi-Supervised Classification with Graph Convolutional Networks}},
  year          = {2016},
  howpublished  = {arXiv:1609.02907},
  eprint        = {1609.02907},
  archiveprefix = {arXiv},
  url           = {https://arxiv.org/abs/1609.02907},
}

@article{kuijken1995nearly,
  author        = {Konrad Kuijken and John Dubinski},
  title         = {{Nearly self-consistent disc-bulge-halo models for galaxies}},
  journal       = {Monthly Notices of the Royal Astronomical Society},
  volume        = {277},
  number        = {4},
  pages         = {1341--1353},
  year          = {1995},
  doi           = {10.1093/mnras/277.4.1341},
}

@article{laurel2025synthesizing,
  author        = {Jacob Laurel and Ignacio Laguna and Jan Hückelheim},
  title         = {{Synthesizing Sound and Precise Abstract Transformers for Nonlinear Hyperbolic PDE Solvers.}},
  journal       = {Proceedings of the ACM on Programming Languages},
  publisher     = {Association for Computing Machinery (ACM)},
  volume        = {9},
  number        = {OOPSLA2},
  pages         = {1063--1091},
  year          = {2025},
  doi           = {10.1145/3763088},
  url           = {https://doi.org/10.1145/3763088},
}

@inproceedings{lecun1998gradient,
  author        = {Yann LeCun and Léon Bottou and Yoshua Bengio and Patrick Haffner},
  title         = {{Gradient-Based Learning Applied to Document Recognition}},
  booktitle     = {Proceedings of the IEEE},
  year          = {1998},
  doi           = {10.1109/5.726791},
  url           = {http://yann.lecun.com/exdb/publis/pdf/lecun-01a.pdf},
}

@article{leskovec2016snap,
  author        = {Leskovec, Jure and Sosič, Rok},
  title         = {{SNAP: A General Purpose Network Analysis and Graph Mining Library}},
  journal       = {ACM Transactions on Intelligent Systems and Technology},
  volume        = {8},
  number        = {1},
  year          = {2016},
  url           = {https://snap.stanford.edu/index.html},
}

@inproceedings{low2017first,
  author        = {T. M. Low and V. N. Rao and M. Lee and D. Popovici and F. Franchetti and S. McMillan},
  title         = {{First look: Linear algebra-based triangle counting without matrix multiplication}},
  booktitle     = {IEEE High Performance Extreme Computing Conference (HPEC)},
  year          = {2017},
  url           = {https://doi.org/10.1109/HPEC.2017.8091046},
}

@article{matta2019comparing,
  author        = {John Matta and Gunes Ercal and Koushik Sinha},
  title         = {{Comparing the speed and accuracy of approaches to betweenness centrality approximation}},
  journal       = {Computational Social Networks},
  publisher     = {Springer Science and Business Media LLC},
  volume        = {6},
  number        = {1},
  year          = {2019},
  doi           = {10.1186/s40649-019-0062-5},
  url           = {https://doi.org/10.1186/s40649-019-0062-5},
}

@misc{murray2023randomized,
  author        = {Riley Murray and James Demmel and Michael W. Mahoney and N. Benjamin Erichson and Maksim Melnichenko and Osman Asif Malik and Laura Grigori and Piotr Luszczek and Michał Dereziński and Miles E. Lopes and Tianyu Liang and Hengrui Luo and Jack Dongarra},
  title         = {{Randomized Numerical Linear Algebra : A Perspective on the Field With an Eye to Software}},
  year          = {2023},
  howpublished  = {arXiv:2302.11474},
  eprint        = {2302.11474},
  archiveprefix = {arXiv},
  url           = {https://arxiv.org/abs/2302.11474},
}

@inproceedings{olson2015algebraic,
  author        = {Luke N. Olson},
  title         = {{Algebraic Multigrid}},
  booktitle     = {Encyclopedia of Applied and Computational Mathematics},
  publisher     = {Springer},
  year          = {2015},
  url           = {https://lukeo.cs.illinois.edu/files/2015_Ol_encamg.pdf},
}

@misc{orban2015pykrylov,
  author        = {Dominique Orban},
  title         = {{pykrylov: A library of Krylov methods in pure Python}},
  year          = {2015},
  url           = {https://github.com/PythonOptimizers/pykrylov/blob/master/pykrylov/lls/lsqr.py#L293},
}

@article{paige1982lsqr,
  author        = {Christopher C. Paige and Michael A. Saunders},
  title         = {{LSQR: An Algorithm for Sparse Linear Equations and Sparse Least Squares}},
  journal       = {ACM Transactions on Mathematical Software},
  volume        = {8},
  number        = {1},
  pages         = {43--71},
  year          = {1982},
  doi           = {10.1145/355984.355989},
  url           = {https://web.stanford.edu/group/SOL/software/lsqr/lsqr-toms82a.pdf},
}

@misc{park2020g,
  author        = {Yeonsu Park and Seongyun Ko and Sourav S Bhowmick and Kyoungmin Kim and Kijae Hong and Wook-Shin Han},
  title         = {{G-CARE: A Framework for Performance Benchmarking of Cardinality Estimation Techniques for Subgraph Matching}},
  year          = {2020},
  url           = {https://dl.acm.org/doi/10.1145/3318464.3389702},
}

@article{plummer1911problem,
  author        = {M. C. Plummer},
  title         = {{On the problem of distribution in globular star clusters}},
  journal       = {Monthly Notices of the Royal Astronomical Society},
  volume        = {71},
  pages         = {460},
  year          = {1911},
}

@misc{polaki2026cifar,
  author        = {Ramya Polaki},
  title         = {{CIFAR Conv-2 Lottery Ticket Hypothesis Experiment}},
  publisher     = {Zenodo},
  year          = {2026},
  url           = {https://zenodo.org/records/22650920},
}

@article{purvis1982full,
  author        = {G. D. Purvis and R. J. Bartlett},
  title         = {{A full coupled-cluster singles and doubles model: The inclusion of disconnected triples}},
  journal       = {J. Chem. Phys.},
  volume        = {76},
  number        = {4},
  pages         = {1910--1918},
  year          = {1982},
  url           = {https://doi.org/10.1063/1.443164},
}

@misc{rustik2025harnessing,
  author        = {Evgeni Rustik and Emiliya Viktoriia and Aliona Tatyana},
  title         = {{Harnessing Tensor Decomposition for High-Dimensional Machine Learning}},
  publisher     = {Institute of Electrical and Electronics Engineers (IEEE)},
  year          = {2025},
  doi           = {10.36227/techrxiv.174417403.38431928/v1},
  url           = {https://doi.org/10.36227/techrxiv.174417403.38431928/v1},
}

@misc{sayhitosandy2020simplex,
  author        = {{sayhitosandy}},
  title         = {{Simplex\_Method}},
  publisher     = {GitHub repository},
  year          = {2020},
}

@article{solomonik2014massively,
  author        = {E. Solomonik and D. Matthews and J. R. Hammond and J. F. Stanton and J. Demmel},
  title         = {{A massively parallel tensor contraction framework for coupled-cluster computations}},
  journal       = {J. Parallel Distrib. Comput.},
  volume        = {74},
  number        = {12},
  pages         = {3176--3190},
  year          = {2014},
  url           = {https://doi.org/10.1016/j.jpdc.2014.06.002},
}

@misc{staff2020particle,
  author        = {{CS 267 Staff}},
  title         = {{Particle Simulation Algorithm}},
  year          = {2020},
  url           = {https://github.com/Berkeley-CS267/hw2-1/blob/master/serial.cpp},
}

@misc{staff2023cs,
  author        = {{CS 267 Staff}},
  title         = {{CS267 HW2-1 Starter Code}},
  year          = {2023},
  url           = {https://github.com/Berkeley-CS267/hw2-1},
}

@misc{staff2025cs,
  author        = {{CS 267 Staff}},
  title         = {{CS267 HW2-1: Parallelizing a Particle Simulation}},
  year          = {2025},
  url           = {https://sites.google.com/lbl.gov/cs267-spr2025/hw-2-1},
}

@article{stanton1991direct,
  author        = {J. F. Stanton and J. Gauss and J. D. Watts and R. J. Bartlett},
  title         = {{A direct product decomposition approach for symmetry exploitation in many-body methods. I. Energy calculations}},
  journal       = {J. Chem. Phys.},
  volume        = {94},
  number        = {6},
  pages         = {4334--4345},
  year          = {1991},
  doi           = {10.1063/1.460620},
  url           = {https://doi.org/10.1063/1.460620},
}

@inproceedings{teuben1995stellar,
  author        = {Peter Teuben},
  title         = {{The Stellar Dynamics Toolbox NEMO}},
  booktitle     = {Astronomical Data Analysis Software and Systems IV},
  publisher     = {Astronomical Society of the Pacific},
  volume        = {77},
  pages         = {398},
  year          = {1995},
  url           = {https://ui.adsabs.harvard.edu/abs/1995ASPC...77..398T},
}

@article{then2014more,
  author        = {Manuel Then and Moritz Kaufmann and Fernando Chirigati and Tuan-Anh Hoang-Vu and Kien Pham and Alfons Kemper and Thomas Neumann and Huy T. Vo},
  title         = {{The More the Merrier}},
  journal       = {Proceedings of the VLDB Endowment},
  volume        = {8},
  number        = {4},
  pages         = {449--460},
  year          = {2014},
  doi           = {10.14778/2735496.2735507},
}

@misc{xiao2017fashion,
  author        = {Han Xiao and Kashif Rasul and Roland Vollgraf},
  title         = {{Fashion-MNIST: a Novel Image Dataset for Benchmarking Machine Learning Algorithms}},
  year          = {2017},
  howpublished  = {arXiv:1708.07747},
  eprint        = {1708.07747},
  archiveprefix = {arXiv},
  url           = {https://arxiv.org/abs/1708.07747},
}

@misc{yan2024scorch,
  author        = {Bobby Yan and Alexander J. Root and Trevor Gale and David Broman and Fredrik Kjolstad},
  title         = {{Scorch: A Library for Sparse Deep Learning}},
  year          = {2024},
  howpublished  = {arXiv:2405.16883},
  eprint        = {2405.16883},
  archiveprefix = {arXiv},
  url           = {https://anonymous.4open.science/r/scorch/README.md},
}

@article{yang2016sparse,
  author        = {Alice C. Yang and Madison Kretzler and Sonja Sudarski and Vikas Gulani and Nicole Seiberlich},
  title         = {{Sparse Reconstruction Techniques in Magnetic Resonance Imaging}},
  journal       = {Investigative Radiology},
  volume        = {51},
  number        = {6},
  pages         = {349--364},
  year          = {2016},
  doi           = {10.1097/RLI.0000000000000274},
  url           = {https://pmc.ncbi.nlm.nih.gov/articles/PMC4948115/},
}

@misc{zajac2017goodbooks,
  author        = {Zygmunt Zając},
  title         = {{goodbooks-10k}},
  year          = {2017},
  url           = {https://github.com/zygmuntz/goodbooks-10k},
}

@misc{zhou2019deconstructing,
  author        = {Hattie Zhou and Janice Lan and Rosanne Liu and Jason Yosinski},
  title         = {{Deconstructing Lottery Tickets: Zeros, Signs, and the Supermask}},
  year          = {2019},
  howpublished  = {arXiv:1905.01067},
  eprint        = {1905.01067},
  archiveprefix = {arXiv},
  url           = {https://arxiv.org/abs/1905.01067},
}

\end{document}